\documentclass[conference]{IEEEtran}
\IEEEoverridecommandlockouts
\usepackage{quantikz}
\usepackage[square,numbers]{natbib}
\usepackage{amsmath,amssymb,amsfonts}
\usepackage{algorithmic}
\usepackage{graphicx}
\usepackage{textcomp}
\usepackage{xcolor}
\usepackage{tikz}
\usepackage{braket}
\usepackage{bm}
\usepackage{hyperref}
\usepackage{booktabs}

\usepackage[colorinlistoftodos,prependcaption,textsize=tiny,textwidth=1cm,color=green]{todonotes}
\usepackage{subcaption}
\usepackage{tikz}
\usetikzlibrary{quantikz2}
\newsavebox{\DSCircuitBox}

\usepackage{amsthm}
\usepackage{mathtools}
 \usepackage{booktabs,threeparttable}
\newtheorem{theorem}{Theorem}
\newtheorem{lemma}[theorem]{Lemma}

\newtheorem{observation}[theorem]{Observation}

\newtheorem{assumption}[theorem]{Assumption}

\mathtoolsset{showonlyrefs,showmanualtags}

\theoremstyle{definition}

\newtheorem{remark}[theorem]{Remark}

\definecolor{mlcolor}{RGB}{0,70,180}

\usepackage{mathtools}
\usetikzlibrary{
    arrows.meta,
    backgrounds,
    calc,
    decorations.pathmorphing,
    fit,
    positioning
}

\DeclareMathOperator{\Tr}{Tr}

\newcommand{\plket}[1]{ \left. \left|#1\right\rangle\! \right \rangle_{\mathrm B}}

\usepackage{xspace}
\newcommand{\unicast}{{\normalfont \texttt{Unicast}}\xspace}
\newcommand{\mergecast}{{\normalfont \texttt{Mergecast}}\xspace}
\newcommand{\jce}{{\normalfont \texttt{JCE}}\xspace}
\newcommand{\mce}{{\normalfont \texttt{MCE}}\xspace}

\def\BibTeX{{\rm B\kern-.05em{\sc i\kern-.025em b}\kern-.08em
    T\kern-.1667em\lower.7ex\hbox{E}\kern-.125emX}}

\title{Freeriding on Entanglement Distillation to Achieve Quantum Network Tomography}

\newcommand{\QNTauthor}[4]{%
  \begin{tabular}[t]{@{}c@{}}
    {\normalfont\fontsize{11}{13}\selectfont #1}\\
    {\normalfont\fontsize{8}{10}\selectfont\itshape #2}\\
    {\normalfont\fontsize{10}{12}\selectfont\itshape #3}\\
    {\normalfont\fontsize{10}{12}\selectfont #4}
  \end{tabular}%
}

\author{%
  \begin{tabular}{@{}c@{\hspace{12pt}}c@{\hspace{12pt}}c@{}}
    \QNTauthor
      {Mengmeng Wang}
      {Department of Computer Science and Engineering}
      {The Chinese University of Hong Kong}
      {mmwang26@cse.cuhk.edu.hk}
    &
    \QNTauthor
      {Xuchuang Wang}
      {Department of Computer Science}
      {Hong Kong Baptist University}
      {xuchuangw@hkbu.edu.hk}
    &
    \QNTauthor
      {Maoli Liu}
      {Department of Computer Science and Engineering}
      {The Chinese University of Hong Kong}
      {mlliu@cse.cuhk.edu.hk}
    \\[1.2em]    \\                         % 结束第一排作者
    \noalign{\vskip 8pt}      % 在两排之间插入实际空白
    \multicolumn{3}{@{}c@{}}{%
      \QNTauthor
        {John C.S. Lui}
        {Department of Computer Science and Engineering}
        {The Chinese University of Hong Kong}
        {cslui@cse.cuhk.edu.hk}%
    }
  \end{tabular}%
}

\begin{document}

\maketitle

\begin{abstract}

Entanglement distillation and quantum network tomography (QNT) address complementary needs in noisy quantum networks: the former improves the fidelity of distributed entanglement, while the latter estimates the noisy parameters of a quantum network. Both require local measurements, yet they are typically treated as separate tasks. In this paper, we integrate QNT into end-to-end entanglement distillation by reusing the measurement statistics of the double-selection protocol, collected at peripheral monitors, for link-level characterization, so that distillation measurements come \emph{for free} with respect to tomography. For a three-link star network with unknown Pauli channels, we combine \unicast{} and modified \mergecast{} preparations with Clifford dressing to identify all three Pauli channels. On this basis, we develop two estimators: the Joint-Coincidence Estimator (\jce{}), which exploits joint $X/Z$ coincidence statistics under a source-state fidelity condition $F > 1/2$, and the Marginal-Coincidence Estimator (\mce{}), which uses only Z-basis coincidence statistics with uniform Clifford dressing and removes the fidelity condition. We prove that both estimators uniquely identify all three Pauli channels without access to measurement outcomes at the central (internal) node.
Qiskit simulations show that \jce{} and \mce{} recover channel parameters accurately while retaining entangled pairs with \emph{improved fidelity}, and that retaining joint coincidence information improves estimation accuracy. We further extend \jce{} to a  more general network, demonstrating applicability to more general network topologies beyond the three-link  star topology.  
\end{abstract}


\section{Introduction}
\label{sec:introduction}

Distributing reliable entanglement across noisy quantum networks
is essential for secure communication~\cite{quantumsecretsharing1999}, distributed quantum computing~\cite{distribtued1999}, and networked quantum sensing~\cite{Wehner2018QuantumInternet}.
% Shared entanglement enables quantum information processing
% between distant nodes, but its effectiveness is limited by noise
% introduced during distribution.
However, noise introduced during distribution degrades shared entangled states and limits their usefulness.
Entanglement distillation and quantum network tomography (QNT)
address two complementary aspects of this problem.

Entanglement distillation uses local operations and classical
communication (LOCC) to probabilistically
 convert multiple noisy entangled pairs
into fewer pairs of higher fidelity~\cite{PhysRevLett.76.722,Deutsch_1996}.
% It provides a means to recover useful entanglement from imperfect
It can recover useful entanglement from imperfect
physical links and is an important component of quantum repeater
architectures~\cite{Briegel1998Repeaters}.
For distributed quantum computing, improving the fidelity of shared entangled pairs
supports more reliable teleportation and quantum operations
between processors~\cite{Wehner2018QuantumInternet}.

QNT~\cite{wang2025quantumnetworktomographygeneral} infers the noise parameters of internal quantum network links from
measurements performed at accessible peripheral nodes, termed
\emph{monitors}~\cite{Andrade2024QNT}.
The fidelity of an end-to-end state alone is insufficient to determine these link-level noise parameters. 
Estimates of these parameters help diagnose
noisy links and guide distillation protocols.
For distributed quantum computing, they provide information for
predicting communication errors and selecting entanglement
distribution paths. 
% Note that the fidelity of an end-to-end state alone does not identify
% which internal links introduce the noise; QNT seeks to infer
% this link-level information from endpoint observations.
Together, entanglement distillation and QNT support the characterization and improvement of distributed quantum resources. 
Integrating them is particularly attractive when generating entanglement is costly and measurement access is restricted to peripheral nodes.

% Entanglement distillation and QNT have largely developed along
% independent directions. Distillation improves the quality of
% shared entanglement through LOCC, with protocols designed to support long-distance
% distribution and tolerate imperfect local operations~\cite{PhysRevLett.76.722,Deutsch_1996,Briegel1998Repeaters,PhysRevA.80.042308}.
% QNT instead seeks to identify internal link noise from end-to-end
% observations, with approaches extending from restricted noise
% models on star networks to general Pauli channels and broader
% network topologies
% \cite{Andrade2022MultipartiteQNT,Andrade2023FlipStars,
% Andrade2024QNT,wang2025quantumnetworktomographygeneral}.

Despite their different objectives, entanglement distillation
and the QNT protocols considered here share a common operational feature: both rely on local measurements at accessible
nodes and classical processing of the outcomes. In distillation,
these outcomes determine whether an output pair should be retained; in
QNT, their statistics are used to infer internal link parameters.
% This common operation raises the question of whether we can use
% distillation measurement statistics for another purpose.
This raises the question  of whether we can use distillation measurement statistics for QNT.

Casapao et al.\ \cite{Casapao2025DistiMator} pioneered the integration of entanglement
distillation and quantum state estimation with
Disti-Mator, which
uses measurement statistics collected during entanglement
distillation to estimate the $X$-, $Y$-, and $Z$-basis parameters
that fully characterize a Bell-diagonal state under a  source-state fidelity
condition $F>1/2$.
Their subsequent work~\cite{Casapao_2025} developed a double-selection-based estimator using the marginal and joint coincidence statistics
collected during distillation, as reviewed  in \S~\ref{subsec:doub}.
Motivated by their approach, we identify a natural starting
point for QNT: the states shared by peripheral monitors
encode information about the individual links that we
use to distribute them.
\emph{We can therefore not only distill these states but also
estimate their parameters, and then use these estimates
to infer individual link parameters.}
We thus integrate QNT into end-to-end distillation by using
distillation measurement statistics for link characterization
while also generating higher-fidelity entangled pairs,
thereby obtaining the \emph{best of both worlds}.

Realizing this idea requires overcoming two challenges. First,
state estimation does not automatically imply link identifiability.
In a three-link star network with unknown Pauli channels (which we will elaborate in \S~\ref{sec:problem-formulation}), direct \unicast{}
transmission yields pairwise products of link-level Pauli transfer
matrix (PTM) eigenvalues. From these products, one can estimate the absolute values of the link parameters but with a sign ambiguity. To resolve this ambiguity, we adapt the \mergecast{}
and channel-dressing techniques introduced
in \cite{wang2025quantumnetworktomographygeneral} to prepare
Bell-diagonal states for the double-selection protocol~\cite{PhysRevA.80.042308}.
\mergecast{} provides estimates of three-link correlations,
while Clifford dressing makes the required Pauli components
accessible. We combine these estimates with those of the pairwise products in the Joint-Coincidence Estimator (\jce{}), enabling estimation of both the magnitudes and signs of the link parameters.

Second, \jce{} requires a source-state fidelity condition
to resolve the sign ambiguity in estimating the three
channel parameters $q_X$, $q_Y$, and $q_Z$ from
double-selection measurement statistics.
This requirement restricts the noise regimes in which
\jce{} applies. To overcome this restriction, we develop the Marginal-Coincidence Estimator (\mce{}) by observing that $q_Z$ can be uniquely determined without imposing any  fidelity condition.
 Applying uniform Clifford dressings
maps the original $X$ and $Y$ components to the effective
$Z$ component. Repeating the estimation in these configurations
therefore enables the estimation of all link parameters
without the source-state fidelity condition.

Our contributions are summarized as follows:
\begin{itemize}
    \item In \S~\ref{sec:dist-qnt}, we develop a distillation-assisted QNT framework for a
    three-link star network \footnote{
    A three-link star network consists of a central
node connected to three peripheral monitors.
We also illustrate how to extend our method  to general
networks in \S~\ref{sub2}.} with unknown Pauli channels. The framework
    integrates \unicast{} and adapted \mergecast{} preparations with
    double-selection measurements at peripheral monitors, using
    measurement statistics from both accepted and rejected attempts for estimation.
    The central node performs prescribed operations without exposing
    measurement outcomes to the tomography procedure.

\item In \S~\ref{linkpa}, we construct two estimators, \jce{} and \mce{}, to identify
the parameters of each Pauli channel in the three-link star network.
\jce{} combines estimates of pairwise and three-link correlations
with uniform Clifford dressing under the specified
source-state fidelity condition $F>1/2$.
\mce{} combines $Z$-basis coincidence statistics with uniform
Clifford dressing and requires no source-state fidelity condition.
\item In \S~\ref{sec:numerical-experiments}, we evaluate \jce{} and \mce{} through
Qiskit simulations and compare their estimation accuracy
with existing QNT methods under different measurement
budgets and prior assumptions. The results demonstrate
the benefit of joint coincidence statistics for estimation
and show that both estimators can recover channel parameters
while retaining entangled pairs with \emph{improved fidelity}.
We further extend \jce{} to a more general network,
demonstrating its applicability beyond the three-link
star topology.

\end{itemize}

\section{Preliminaries}

\subsection{Pauli--Liouville Representation}

To facilitate the analysis of distillation, we present the Pauli--Liouville representation \cite{Lin2021} in the two-qubit scenario below.
Let
\(
\mathbb{P}_2 \coloneqq\{I,X,Y,Z\}^{ \otimes 2}
\)
denote the two-qubit Pauli operator basis, which is a
complete orthogonal basis for the operator space
$\mathcal{L}\bigl((\mathbb{C}^{2})^{\otimes 2}\bigr)$ under the
Hilbert--Schmidt inner product. Then, every two-qubit operator $\mathcal{G}$ can be uniquely expressed as a linear combination of the elements of $\mathbb P_2$.
% admits a unique Pauli
% expansion as a linear combination of the Pauli basis elements.
Define the Pauli coefficient associated with
$P\in\mathbb{P}_2$ as
\begin{equation}
        s_P(\mathcal G)\coloneqq\operatorname{Tr}\!\left(P^{\dagger}\mathcal{G}\right),
\end{equation}
we can express $\mathcal{G}$  by
$    \mathcal{G}=\frac{1}{4}\sum_{P\in\mathbb{P}_2}s_P(\mathcal{G})P.$

Following the Pauli-Liouville representation~\cite{Lin2021},
we introduce the \(\left|\cdot\right\rangle\!\rangle\)  notation, and with it, the state can be expressed as a column vector $  \left|\rho\right\rangle\!\rangle
        \coloneqq\bigl[s_P(\rho)\bigr]^T_{P\in\mathbb{P}_2}.$
        
For a two-qubit linear map \(\mathcal E\), its Pauli transfer matrix (PTM) \(R_{\mathcal E}\) is a \(16\times16\) matrix, whose entries are
\begin{equation}
    \left(R_{\mathcal E}\right)_{P,Q}
    \coloneqq\frac{1}{4}\Tr\!\left[P^\dagger\mathcal E(Q)\right],
    \text{ for any } P,Q\in\mathbb{P}_2.
    \label{eq:ptm-definition}
\end{equation}
Consequently, the output state of applying the operator \(\mathcal E\) to an input state \(\rho\) can be expressed by  $
        \left|\mathcal E(\rho)\right\rangle\!\rangle
         =R_{\mathcal E}\left|\rho\right\rangle\!\rangle.$

\subsection{Pauli Channels in Bell-Diagonal Basis}

% Bell states are particularly convenient for describing two-qubit
% entanglement under Pauli noise because single-qubit Pauli errors
% permute the Bell states. 
The Bell basis (composed by Bell states) is particularly convenient for describing two-qubit
entanglement under Pauli noise. The four Bell states are
\begin{equation}
    \ket{\Phi^\pm}
    =
    \frac{\ket{00}\pm\ket{11}}{\sqrt{2}},
    \qquad
    \ket{\Psi^\pm}
    =
    \frac{\ket{01}\pm\ket{10}}{\sqrt{2}}.
\end{equation}
 % because applying a single-qubit Pauli error to one half of a Bell pair maps it to another Bell state.

A Bell-diagonal state $\rho$ is diagonal in the Bell basis and belongs to the operator subspace
\begin{equation}
    \mathcal S_{\mathrm B}
    \coloneqq
    \operatorname{span}\{II,XX,YY,ZZ\}.
    \label{eq:bell-diagonal-subspace}
\end{equation} 
Using the Pauli coefficients defined above,  we define its restricted Pauli--Liouville vector as
\begin{equation}
    \plket{\rho}
    \coloneqq
    \begin{bmatrix}
        s_{II}(\rho)  &
        s_{XX}(\rho)  &
        s_{Y Y}(\rho) &
        s_{Z Z}(\rho)
    \end{bmatrix}^{ T},
    \label{eq:restricted-pauli-liouville-vector}
\end{equation}
and its fidelity  with respect to
$\ket{\Phi^+}$   as
\begin{equation}
    \begin{aligned}
        F(\rho)
         & =\frac{1}{4}\left[
                           s_{I I}(\rho)
                           +s_{X X}(\rho)
                           -s_{Y Y}(\rho)
                           +s_{Z Z}(\rho)
                           \right].
    \end{aligned}
    \label{eq:bell-state-fidelity}
\end{equation}

Consider the single-qubit Pauli channel
\begin{equation}
    \mathcal P(\sigma)
    =
    A\sigma
    +BX\sigma X
    +CY\sigma Y
    +DZ\sigma Z,
    \label{eq:single-qubit-pauli-channel}
\end{equation}
where
\(
A, B, C, D\geq 0
\) and \(
A+B+C+D=1.
\)
If the first qubit is unaffected while the second qubit undergoes
\(\mathcal P\), the corresponding two-qubit channel is
\(
\mathcal E=\mathcal I\otimes\mathcal P,
\)
where \(\mathcal I\) denotes the identity channel.
Applying this channel to the  Bell state
\(\ket{\Phi^+}\) produces the Bell-diagonal state
\begin{equation}
    \begin{aligned}
        \rho
         & =
        \mathcal E\left(\ket{\Phi^+}\!\bra{\Phi^+}\right) \\
         & =
        A\ket{\Phi^+}\!\bra{\Phi^+}
                       {+}B\ket{\Psi^+}\!\bra{\Psi^+}
                                         {+}C\ket{\Psi^-}\!\bra{\Psi^-}
                                                           {+}D\ket{\Phi^-}\!\bra{\Phi^-}.
    \end{aligned}
    \label{eq:pauli-channel-output-state}
\end{equation}
Its restricted Pauli--Liouville vector is
\begin{equation}
    \plket{\rho}
    =
    \begin{bmatrix}
        1 & q_X & -q_Y & q_Z
    \end{bmatrix}^{T},
    \label{eq:pauli-channel-output-vector}
\end{equation}
where $  1,      q_X
        \coloneqq
        2(A+B)-1,                           
        q_Y
        \coloneqq
        2(A+C)-1,                           
        q_Z
        \coloneqq
        2(A+D)-1$  are also the eigenvalues of the single-qubit
Pauli channel on \(I,X,Y,Z\), respectively. The parameters $q_X,q_Y,q_Z$ lie in $[-1,1]$, which gives rise to
the identifiability challenge discussed in \S~\ref{subsec:direct-nt}. Since the map from $(A,B,C,D)$ to $(1,q_X,q_Y,q_Z)$ is
invertible, the Pauli coefficients of $\rho$ uniquely determine
the channel probabilities.

As stated in \eqref{eq:ptm-definition}, the full PTM
\(R_{\mathcal E}\) is a \(16\times16\) matrix. However, $\mathcal S_{\mathrm B}$ is invariant under $\mathcal E$,
meaning that $\mathcal E(\mathcal{G})\in\mathcal S_{\mathrm B}$ for every
$\mathcal{G}\in\mathcal S_{\mathrm B}$. Therefore, the action of \(\mathcal E\) on
$\mathcal{S}_B$ can be described by its restriction to
\(\mathcal S_B\). With respect to the ordered basis
$\{II,XX,YY,ZZ\}$, the resulting \(4\times4\) PTM is
\begin{equation}
    \begin{aligned}
        \left.R_{\mathcal E}\right|_{\mathcal S_B}
         & =
        \operatorname{diag}(1,q_X,q_Y,q_Z).
    \end{aligned}
    \label{eq:pauli-channel-ptm}
\end{equation}

\subsection{Double-Selection Protocol}
\label{doub}\label{subsec:doub}

\begin{figure*}[tb]
    \centering
    \resizebox{\textwidth}{!}{%
        \begin{tikzpicture}[x=1cm,y=1cm,line cap=round,line join=round]
% ------------------------------------------------------------------
% Local styles and helper commands (kept inside the figure scope)
% ------------------------------------------------------------------
\tikzset{
  dsPanel/.style={draw=black!55,line width=0.8pt},
  dsArrow/.style={-{Triangle[length=4.5mm,width=4.2mm]},draw=black!55,line width=3.2pt},
  dsWire/.style={draw=black,line width=0.75pt},
  dsEnt/.style={decorate,decoration={snake,amplitude=0.82mm,segment length=2.7mm},draw=black,line width=0.72pt},
  dsNoise/.style={decorate,decoration={snake,amplitude=1.55mm,segment length=5.2mm},draw=black!32,line width=0.65pt}
}

% Helper: glossy qubit node
\newcommand{\dsBall}[3]{%
  \shade[ball color=#3,draw=black!65,line width=0.55pt] (#1,#2) circle (2.35mm);
  \fill[white,opacity=0.34] (#1-0.045,#2+0.05) circle (0.55mm);
}

% Helper: smaller glossy qubit node
\newcommand{\dsMiniBall}[3]{%
  \shade[ball color=#3,draw=none] (#1,#2) circle (1.75mm);
  \fill[white,opacity=0.30] (#1-0.03,#2+0.032) circle (0.38mm);
}

% Helper: Bell pair between two horizontal stations
% A single sinusoidal-looking strand on a straight baseline.
\newcommand{\dsPair}[3]{%
  \draw[
    decorate,
    decoration={snake,amplitude=0.95mm,segment length=3.3mm},
    draw=black,
    line width=0.82pt
  ] (#1+0.15,#3) -- (#2-0.15,#3);
  \dsBall{#1}{#3}{blue!22!violet!45}
  \dsBall{#2}{#3}{blue!22!violet!45}
}

% Helper: a single sinusoidal-looking vertical entanglement strand
\newcommand{\dsVerticalEnt}[3]{%
  \draw[
    decorate,
    decoration={snake,amplitude=0.78mm,segment length=3.0mm},
    draw=black,
    line width=0.82pt
  ] (#1,#2) -- (#1,#3);
}

% Helper: CNOT symbols
\newcommand{\dsCtrl}[2]{\fill (#1,#2) circle (1.05mm);}
\newcommand{\dsTarg}[2]{%
  \draw[line width=0.8pt] (#1,#2) circle (2.25mm);
  \draw[line width=0.8pt] (#1-0.16,#2)--(#1+0.16,#2);
  \draw[line width=0.8pt] (#1,#2-0.16)--(#1,#2+0.16);
}

% Helper: meter box
\newcommand{\dsMeter}[3]{%
  \draw[line width=0.72pt] (#1-0.28,#2-0.22) rectangle (#1+0.28,#2+0.22);
  \draw[line width=0.65pt] (#1-0.16,#2-0.08) arc[start angle=180,end angle=0,radius=0.16];
  \draw[line width=0.65pt] (#1,#2-0.08)--(#1+0.085,#2+0.055);
  \node[anchor=west,font=\scriptsize] at (#1+0.36,#2) {$#3$};
}

% ------------------------------------------------------------------
% Left panel: noisy entangled pairs
% ------------------------------------------------------------------
\draw[dsPanel] (0.15,0.85) rectangle (4.25,5.95);
\dsPair{0.82}{3.58}{5.40}
\dsPair{0.82}{3.58}{4.74}
\dsPair{0.82}{3.58}{4.08}
\dsPair{0.82}{3.58}{3.42}
\fill (2.20,2.95) circle (0.045);
\fill (2.20,2.78) circle (0.045);
\fill (2.20,2.61) circle (0.045);
\node[font=\bfseries\normalsize] at (2.20,1.75) {Noisy entangled pairs};
\node[font=\normalsize] at (2.20,1.30) {Fidelity: $F_{\mathrm{in}}=0.80$};

% Arrow into the protocol
\draw[dsArrow] (4.27,3.42)--(4.92,3.42);

% ------------------------------------------------------------------
% Middle panel: double-selection protocol
% ------------------------------------------------------------------
\draw[draw=blue!75!black,line width=1.1pt,rounded corners=2.8mm]
      (4.95,1.45) rectangle (11.60,5.95);
\node[font=\bfseries\Large,text=blue!75!black] at (8.28,5.58)
      {Double-selection protocol};

% Wire y-coordinates
\def\ya{5.00}\def\yb{4.45}\def\yc{3.90}
\def\yA{3.00}\def\yB{2.45}\def\yC{1.90}
% staggered input x-coordinates
\def\xa{5.45}\def\xb{5.83}\def\xc{6.21}
\def\xend{10.62}

% Alice wires
\draw[dsWire] (\xa,\ya)--(\xend,\ya);
\draw[dsWire] (\xb,\yb)--(\xend,\yb);
\draw[dsWire] (\xc,\yc)--(\xend,\yc);
% Bob wires
\draw[dsWire] (\xa,\yA)--(\xend,\yA);
\draw[dsWire] (\xb,\yB)--(\xend,\yB);
\draw[dsWire] (\xc,\yC)--(\xend,\yC);

% Three shared Bell pairs: curved vertical wavy lines
\dsVerticalEnt{\xa}{\ya-0.13}{\yA+0.13}
\dsVerticalEnt{\xb}{\yb-0.13}{\yB+0.13}
\dsVerticalEnt{\xc}{\yc-0.13}{\yC+0.13}
\foreach \xx/\yt/\ybott in {\xa/\ya/\yA,\xb/\yb/\yB,\xc/\yc/\yC}{
  \dsMiniBall{\xx}{\yt}{blue!28!violet!42}
  \dsMiniBall{\xx}{\ybott}{blue!28!violet!42}
}

% Alice local double selection
\dsCtrl{8.02}{\ya}\dsTarg{8.02}{\yb}\draw[line width=0.8pt](8.02,\ya)--(8.02,\yb);
\dsTarg{9.18}{\yb}\dsCtrl{9.18}{\yc}\draw[line width=0.8pt](9.18,\yb)--(9.18,\yc);
\dsMeter{10.52}{\yb}{Z}
\dsMeter{10.52}{\yc}{X}

% Bob local double selection
\dsCtrl{8.02}{\yA}\dsTarg{8.02}{\yB}\draw[line width=0.8pt](8.02,\yA)--(8.02,\yB);
\dsTarg{9.18}{\yB}\dsCtrl{9.18}{\yC}\draw[line width=0.8pt](9.18,\yB)--(9.18,\yC);
\dsMeter{10.52}{\yB}{Z}
\dsMeter{10.52}{\yC}{X}

% Branching arrows
\draw[dsArrow] (11.60,4.72)--(12.38,5.05);
\draw[dsArrow] (11.60,2.45)--(12.38,2.15);

% ------------------------------------------------------------------
% Upper-right-middle panel: distilled copies
% ------------------------------------------------------------------
\draw[dsPanel] (12.40,3.40) rectangle (17.12,5.95);
\dsPair{13.42}{16.10}{5.58}
\dsPair{13.42}{16.10}{5.04}
\fill (14.76,4.70) circle (0.04);
\fill (14.76,4.58) circle (0.04);
\fill (14.76,4.46) circle (0.04);
\node[font=\bfseries\normalsize] at (14.76,4.15) {Distilled copies};
\node[font=\normalsize] at (14.76,3.72) {Fidelity: $F_{\mathrm{out}}\approx0.89$};

% ------------------------------------------------------------------
% Lower-right-middle panel: measurement statistics
% ------------------------------------------------------------------
\draw[dsPanel] (12.40,0.85) rectangle (17.12,3.15);
% Three histogram icons
\foreach \x/\shade in {13.20/45,14.76/72,16.32/92}{
  \fill[blue!\shade,rounded corners=1.1mm] (\x-0.50,2.10) rectangle (\x+0.50,2.94);
  \fill[white] (\x-0.34,2.26) rectangle (\x-0.23,2.72);
  \fill[white] (\x-0.12,2.26) rectangle (\x-0.01,2.44);
  \fill[white] (\x+0.10,2.26) rectangle (\x+0.21,2.59);
  \fill[white] (\x+0.32,2.26) rectangle (\x+0.41,2.78);
  \draw[white,line width=0.55pt] (\x-0.37,2.22)--(\x+0.43,2.22);
}
\node[font=\bfseries\normalsize] at (14.76,1.15) {Measurement statistics};
% \node[font=\normalsize,align=center] at (14.76,1.91)
%       {$\hat p_X$\\[-1mm]$\hat p_Z$\\[-1mm]$\hat p_{XZ}$};
\node[font=\normalsize,align=center] at (13.20,1.81)
      {$\hat p_X$};

      \node[font=\normalsize,align=center] at (14.76,1.81)
      {$\hat p_Z$};
      \node[font=\normalsize,align=center] at (16.32,1.81)
      {$\hat p_{XZ}$};
\draw[dsArrow] (17.12,2.45)--(17.91,2.45);

% ------------------------------------------------------------------
% Right panel: state estimation
% ------------------------------------------------------------------
\draw[dsPanel] (17.94,0.85) rectangle (24.58,5.95);
\node[font=\bfseries\Large] at (21.26,5.52) {State estimation};

% Axes
\draw[-{Triangle[length=2.8mm,width=2.6mm]},line width=1.0pt]
      (18.82,1.83)--(24.25,1.83);
\draw[-{Triangle[length=2.8mm,width=2.6mm]},line width=1.0pt]
      (18.82,1.83)--(18.82,5.05);

% Confidence band
\fill[blue!18,opacity=0.70]
  plot[smooth] coordinates {
    (18.88,4.709)(19.05,3.917)(19.22,3.325)(19.42,2.844)(19.62,2.533)
    (19.84,2.311)(20.05,2.178)(20.29,2.089)(20.53,2.030)(20.77,1.993)
    (21.04,1.963)(21.34,1.941)(21.66,1.926)(22.02,1.919)(22.40,1.911)
    (22.82,1.904)(23.24,1.897)(23.65,1.889)(24.02,1.882)}
  --
  plot[smooth] coordinates {
    (24.02,1.837)(23.65,1.841)(23.24,1.845)(22.82,1.849)(22.40,1.852)
    (22.02,1.860)(21.66,1.867)(21.34,1.874)(21.04,1.889)(20.77,1.911)
    (20.53,1.934)(20.29,1.971)(20.05,2.030)(19.84,2.119)(19.62,2.252)
    (19.42,2.489)(19.22,2.807)(19.05,3.251)(18.88,3.917)} -- cycle;

% Mean RMSE curve
\draw[blue!80!black,line width=1.15pt]
  plot[smooth] coordinates {
    (18.88,4.250)(19.05,3.584)(19.22,3.029)(19.42,2.622)(19.62,2.363)
    (19.84,2.178)(20.05,2.074)(20.29,2.015)(20.53,1.971)(20.77,1.941)
    (21.04,1.919)(21.34,1.904)(21.66,1.893)(22.02,1.885)(22.40,1.878)
    (22.82,1.873)(23.24,1.868)(23.65,1.864)(24.02,1.860)};
\node[font=\normalsize] at (21.55,1.43) {Repetitions $N$};
\node[font=\normalsize,rotate=90] at (18.34,3.42) {Estimation error (MSE)};

% In-figure note, following the reference graphic
\end{tikzpicture}%
    }
    \caption{
        Illustration of the double-selection protocol, with an example
        demonstrating its dual role in entanglement distillation and
        state estimation.
        Initially, Alice and Bob share independent copies of a Bell-diagonal
        state with fidelity $0.80$.
        In each attempt, three pairs undergo bilateral CNOT operations,
        after which the second and third pairs are measured in the
        $Z$ and $X$ bases, respectively.
        Under ideal local operations and measurements, the first pair is
        retained when Alice's and Bob's outcomes coincide in both bases,
        yielding an output state with fidelity approximately $0.89$.
        Meanwhile, measurement records from all attempts, including
        unsuccessful ones, are used to estimate the input state.
    }
    \label{fig:double-selection-circuit}
\end{figure*}
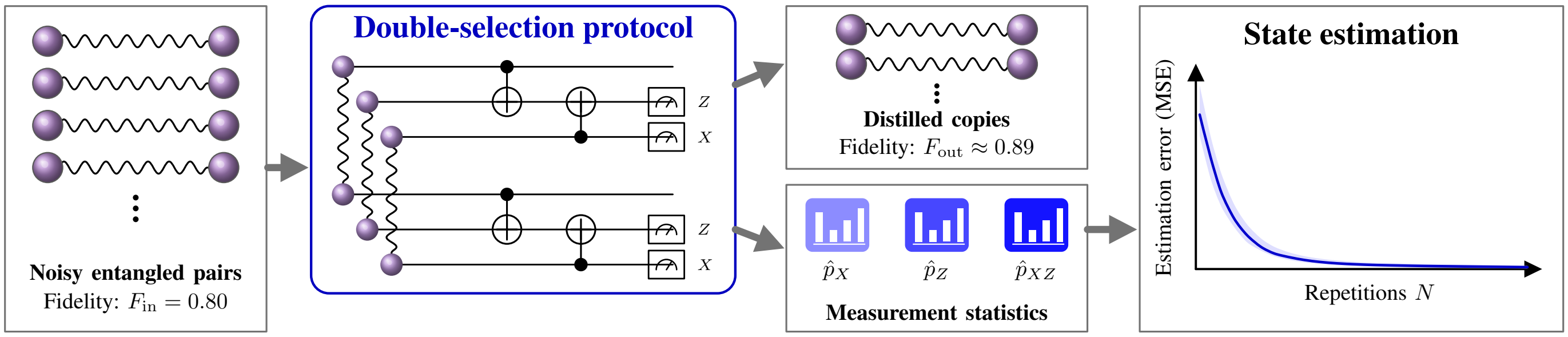

% Entanglement distillation aims to  probabilistically
%  transform multiple copies of a noisy
% entangled pair into  fewer pairs with higher fidelity to a target Bell
% state $\ket{\Phi^+}$.
% For example, the protocol considered here uses two noisy 
% pairs to probabilistically increase the fidelity of a third pair.
% Recent work has shown that measurement statistics collected during
% entanglement distillation can also be used for state
% estimation~\cite{Casapao_2025}.

% We consider the double-selection protocol introduced by Fujii and
% Yamamoto~\cite{PhysRevA.80.042308}.
% Figure~\ref{fig:double-selection-circuit} illustrates its dual role:
% successful attempts yield purified entangled pairs, while measurement
% records from all attempts are used to estimate the input
% Bell-diagonal state under the conditions specified below.

We consider the double-selection protocol introduced by Fujii and Yamamoto~\cite{PhysRevA.80.042308}, which uses two noisy pairs to probabilistically
increase the fidelity of a third pair.
Figure~\ref{fig:double-selection-circuit} illustrates its dual role:
successful attempts yield purified entangled pairs, while measurement
records from all attempts are used to estimate the input
Bell-diagonal state under the conditions specified below.
To illustrate the protocol, consider the case where
Alice and Bob initially share three independent copies of the
Bell-diagonal state (called \emph{source state}) in \eqref{eq:pauli-channel-output-vector} through a noisy quantum channel. Denote the copies by
\(\rho_1,\rho_2,\rho_3\), with
\(\rho_1=\rho_2=\rho_3=\rho\). The double-selection circuit is shown in
Fig.~\ref{fig:double-selection-circuit}; see
\cite{PhysRevA.80.042308} for its details.

% To illustrate the protocol, consider the case where
% Alice and Bob initially share three independent copies of the
% Bell-diagonal state (called \emph{source state}) in \eqref{eq:pauli-channel-output-vector} through a noisy quantum channel. Denote the copies by
% \(\rho_1,\rho_2,\rho_3\), with
% \(\rho_1=\rho_2=\rho_3=\rho\). The double-selection circuit is shown in
% Fig.~\ref{fig:double-selection-circuit}; see
% \cite{PhysRevA.80.042308} for its details.
% \begin{enumerate}
%     \item Alice and Bob each locally apply a  CNOT gate, using their qubit
%           from $\rho_1$ as the control and their qubit from $\rho_2$ as
%           the target.

%     \item They each locally apply  a second local CNOT gate, using their qubit
%           from $\rho_3$ as the control and their qubit from $\rho_2$ as
%           the target.
%     \item They measure \(\rho_2\) in the \(Z\) basis and \(\rho_3\) in
%           the \(X\) basis. Let \(z_A,z_B\) and \(x_A,x_B\) denote the local
%           outcomes of Alice and Bob, respectively.

%     \item They retain \(\rho_1\) if and only if
%           \(z_A=z_B\) and \(x_A=x_B\); otherwise, they discard it.
% \end{enumerate}

Let $p_X$ and $p_Z$ denote the probabilities that Alice's and
Bob's outcomes coincide in the $X$- and $Z$-basis measurements,
respectively, and let $p_{XZ}$ denote the probability that both
coincidences occur. The latter is also the \emph{acceptance
probability} of the protocol. Repeated executions of the circuit
provide  estimates of these probabilities.
The following estimation result follows from the double-selection statistics derived by Casapao et al.~\citep[Sec.~III-A]{Casapao_2025}.

\begin{lemma}[Estimation from double-selection statistics]
    \label{lem:double-selection-statistics}
    Let \(\rho\) be the Bell-diagonal state in
    \eqref{eq:pauli-channel-output-vector}. If
    \(F(\rho)>1/2\), then, under ideal local operations and measurements,
    the coincidence probabilities \(p_X,p_Z,p_{XZ}\) uniquely determine
    the PTM eigenvalues \(q_X,q_Y,q_Z\).
Specifically, we have
    \begin{equation}
        \begin{aligned}
            q_Z
             & =\sqrt[3]{2p_Z-1}, \\
            q_X
             & =\sqrt{2p_X-1},    \\
            q_Y
             & =
            \sqrt{
                \frac{
                    4p_{XZ}-2p_X-2p_Z+1
                }{
                    \sqrt[3]{2p_Z-1}
                }
            }.
        \end{aligned}
        \label{eq:double-selection-inversion}
    \end{equation}
\end{lemma}

% \begin{proof}
% The condition \(F(\rho)>1/2\) implies
% \(q_X,q_Y,q_Z>0\). Therefore, the positive solution of
% \eqref{eq:double-selection-probabilities} is unique and is given by
% Hence, \(p_X,p_Z,p_{XZ}\) uniquely determine
% \(q_X,q_Y,q_Z\). 
% \end{proof}

    \begin{observation}
        \label{lem3}
        The estimation of parameter $q_Z$ in the double-selection protocol is unique by itself and does not rely on the fidelity condition \(F(\rho)> \frac 1 2\).
    \end{observation}
    Later on, we will leverage this observation  to remove the requirement of the \(F(\rho)> \frac 1 2\) condition in our protocols.

\section{Problem Formulation}
\label{sec:problem-formulation}

\textbf{Star Quantum Network.} To ease the presentation, let us first consider  a  three-link star quantum network, illustrated in
Fig.~\ref{fig:three-link-star}, which is represented by a graph
\(\mathcal G\coloneqq(\mathcal N,\mathcal L)\), where
\(\mathcal N\) denotes the set of nodes and
\(\mathcal L\) denotes the set of quantum links connecting them.
We model each quantum link as a Pauli channel. Note that general quantum
channels can be converted into effective Pauli channels through
Pauli twirling
\cite{PhysRevA.72.052326,PhysRevA.54.3824}.

Here, \(C\)  is the central node while
\(N_1,N_2,N_3\) are peripheral nodes (monitors).
% as illustrated in Fig.~\ref{fig:three-link-star}.
Each peripheral node $N_\ell$ is connected to the central node $C$ through one
quantum link which is described by a Pauli channel,
\begin{equation}
    \mathcal P_\ell(\!\sigma\!)
    {=}
    A_\ell\sigma
    {+}B_\ell X\sigma X
        {+}C_\ell Y\sigma Y
        {+}D_\ell Z\sigma Z,
\ell {\in}\{\!1,2,3\!\},
    \label{eq:link-pauli-channel}
\end{equation}
where parameters \(A_\ell ,B_\ell ,C_\ell ,D_\ell \geq0\) and
\(A_\ell +B_\ell +C_\ell +D_\ell =1\).
Its nontrivial PTM eigenvalues
\(q_{X,\ell },q_{Y,\ell },q_{Z,\ell }\) are defined in~\eqref{eq:pauli-channel-ptm}.
Each link is therefore completely characterized by
\((q_{X,\ell},q_{Y,\ell},q_{Z,\ell})\).
We  impose the following nonzero condition on the
link channels to simplify the estimation analysis by excluding
degenerate cases\footnote{This condition is sufficient
    for the proposed estimation but is not necessary for
    identifiability. If
    $q_{X,\ell}=q_{Y,\ell}=q_{Z,\ell}=0$, then
    $\mathcal P_\ell$ is completely depolarizing and
    $(\mathcal I\otimes\mathcal P_\ell)(\rho)=I\otimes I/4$ for every
    Bell-diagonal state $\rho$ \cite{gottesman2026surviving}. Such a link erases all correlations and can
    be treated as a failed link using existing link-failure identification
    methods~\cite{inproceedings,10.1007/978-3-540-24668-8_19}. If only some PTM
    eigenvalues vanish, the Clifford dressings in
    \S\ref{subsec:Clifford-dressing} can permute the zero and nonzero
    entries. Alternative configurations may then recover the remaining
    parameters whenever enough nonsingular product equations
    are available. }.
\begin{assumption}[Nonzero PTM eigenvalues]
    \label{ass:nonzero-eigenvalues}
    For every link \(\ell\in\{1,2,3\}\), all nontrivial PTM
    eigenvalues are nonzero.
\end{assumption}

\textbf{Peripheral Monitors and End-to-End Access.}
The peripheral nodes \(N_1,N_2,N_3\), referred to as
\emph{monitors}, provide the state preparation and measurement
(SPAM) capabilities used for network tomography.
The central node \(C\) can route quantum systems, perform prescribed
local operations, including quantum gates \(S\), \(H\), and controlled-NOT (CNOT) gates,
and discard auxiliary qubits. However, its SPAM capabilities, if
present, are inaccessible to the tomography procedure.

We emphasize that this access model follows the end-to-end monitoring framework
in the classical network tomography literature and is also adopted
in quantum network tomography~\cite{wang2025quantumnetworktomographygeneral,
    He_Ma_Swami_Towsley_2021}.
It also reflects practical scenarios in which peripheral nodes
are accessible to users, whereas the central node is managed by
a quantum network service provider that permits prescribed operations but does
not grant users access to its internal SPAM capabilities or
measurement records.

\textbf{End-to-End Distillation.}
We consider only end-to-end (path-level) entanglement
distillation between monitors, whose local measurement
outcomes are accessible for tomography.
Specifically, we apply the double-selection protocol
in \S~\ref{doub} to entangled pairs shared between monitors.
The protocol conditionally retains an output pair and
provides measurement statistics for estimating the
input Bell-diagonal state.

Under $F(\rho)>1/2$, these statistics determine all three
nontrivial parameters by
Lemma~\ref{lem:double-selection-statistics}.
However, $q_Z$ can be determined from $p_Z$ alone
without this condition by Observation~\ref{lem3}.
We combine the resulting end-to-end correlation estimates
to recover individual link parameters.
Therefore, we make the following assumption to apply
Lemma~\ref{lem:double-selection-statistics}
for state estimation.

\begin{assumption}[Fidelity condition]
    \label{ass:fidelity-condition}
    The Bell-diagonal states
    $\rho_{12}$ and $\rho_{13}$, defined in
    ~\eqref{eq:direct-two-link-states1} and~\eqref{eq:direct-two-link-states2},  each have fidelity greater
    than $1/2$ with respect to $\ket{\Phi^+}$.
\end{assumption}

\textbf{Objective.}
Given the three-link star network
\(\mathcal G\) in Fig.~\ref{fig:three-link-star}, our objective is to design end-to-end protocols that use distillation
measurement outcomes to estimate all  channel parameters
\(q_{P,\ell}\), for \(\ell\in\{1,2,3\}\) and
\(P\in\{X,Y,Z\}\). We quantify the estimation accuracy using the mean squared error (MSE),
\begin{equation}\label{22}
    \epsilon_{\mathrm{est}}
    \coloneqq
        \frac{1}{9}
        \sum_{\ell=1}^{3}
        \sum_{P\in\{X,Y,Z\}}
        \left(
        \widehat{q}_{P,\ell}-q_{P,\ell}
        \right)^2
    ,
\end{equation}
where \(\widehat{q}_{P,\ell}\) denotes the estimate of \(q_{P,\ell}\).
Our goal is to minimize this estimation error for a given measurement budget.
\begin{remark}[Extension to general network topologies] \label{remark6}
    \label{rem:general-topology}
    Due to space limitations, this work focuses on the three-link star
    topology, which provides a fundamental setting in which individual
    link parameters can be estimated from end-to-end observations.    % without access to the central node's measurement outcomes.
    The proposed framework can be naturally extended to more general
    quantum network topologies without degree-two nodes based on two
    observations. First, any quantum network without degree-two nodes can
    be viewed as being composed of three-link star substructures. Second,
    for tomography purposes, two consecutive Pauli channels can be
    regarded as a single effective Pauli channel. We illustrate this
    extension through a larger-network example in \S~\ref{sub2}.
    % A more comprehensive treatment is omitted due to space limitations.
\end{remark}

\section{Distillation-Assisted Network Tomography}
\label{sec:dist-qnt}

In this section, we develop a distillation-assisted tomography
protocol for the three-link star network.
\S\ref{subsec:direct-nt} first introduces distillation-assisted \unicast{} and its identifiability limitation.
\S\ref{subsec:mergecast-nt} then introduces distillation-assisted \mergecast{} that provides estimates involving all three links.
\S\ref{subsec:Clifford-dressing} uses Clifford dressing to
obtain the additional estimation needed for complete estimation.
Finally, \S\ref{linkpa} combines these measurement statistics
to construct \jce{} and \mce{} and establish the identifiability
of the three Pauli channels.
% \jce{} requires the source-state fidelity condition
% $F>1/2$, whereas \mce{} removes this requirement
% at the cost of more measurements.

\subsection{Distillation-Assisted \unicast{} }
\label{subsec:direct-nt}

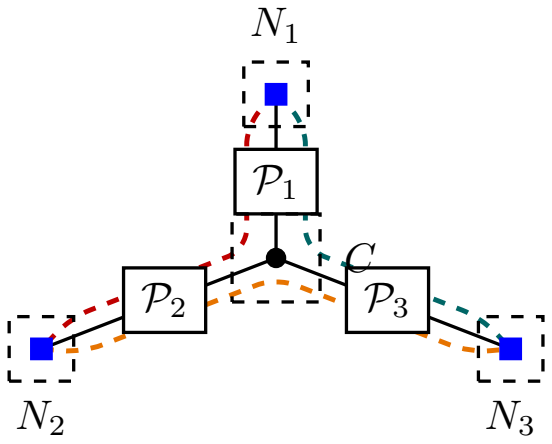
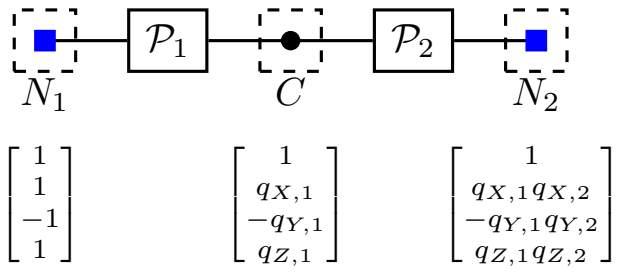
\begin{figure}[tb]
    \centering

    % Shared styles for both diagrams
    \tikzset{
        line/.style={thick},
        proc/.style={
            rectangle, draw, fill=white, thick,
            minimum width=0.7cm,
            minimum height=0.55cm,
            inner sep=1pt
        },
        endpoint/.style={
            rectangle, fill=blue, draw=blue,
            minimum size=0.18cm, inner sep=0pt
        },
        station/.style={
            rectangle, draw, dashed, thick,
            minimum width=0.55cm,
            minimum height=0.55cm
        },
        center/.style={
            circle, fill=black, draw=black,
            minimum size=0.16cm, inner sep=0pt
        },
        pathline/.style={
            very thick, dashed, rounded corners=5pt
        },
        state/.style={font=\scriptsize, align=center}
    }

    % Left panel
    \begin{subfigure}[b]{0.2\textwidth}
        \centering
        \vspace{0pt}
        \resizebox{\linewidth}{!}{%
            \begin{tikzpicture}[yscale=0.62]
                \coordinate (C)  at (0,0);
                \coordinate (A1) at (0,2.25);
                \coordinate (A2) at (-2,-1.25);
                \coordinate (A3) at (2,-1.25);

                % Physical links
                \draw[line] (A1) -- (C);
                \draw[line] (A2) -- (C);
                \draw[line] (A3) -- (C);

                % End-to-end paths
                \draw[pathline,red!75!black]
                    (A1) -- (-0.25,1.85) -- (-0.25,0.12)
                    -- (-1.75,-0.82) -- (A2);

                \draw[pathline,teal!80!black]
                    (A1) -- (0.25,1.85) -- (0.25,0.12)
                    -- (1.75,-0.82) -- (A3);

                \draw[pathline,orange!90!black]
                    (A2) -- (-1.65,-1.30) -- (0,-0.27)
                    -- (1.65,-1.30) -- (A3);

                % Channels
                \node[proc] at (0,1.05) {$\mathcal P_1$};
                \node[proc] at (-0.95,-0.58) {$\mathcal P_2$};
                \node[proc] at (0.95,-0.58) {$\mathcal P_3$};

                % Central node
                \node[station,minimum width=0.75cm,
                    minimum height=0.75cm] at (C) {};
                \node[center] at (C) {};
                \node[right=13pt] at (C) {$C$};

                % Peripheral monitors
                \node[station] at (A1) {};
                \node[endpoint] at (A1) {};
                \node[above=9pt] at (A1) {$N_1$};

                \node[station] at (A2) {};
                \node[endpoint] at (A2) {};
                \node[below=9pt] at (A2) {$N_2$};

                \node[station] at (A3) {};
                \node[endpoint] at (A3) {};
                \node[below=9pt] at (A3) {$N_3$};
            \end{tikzpicture}%
        }
        \caption{Three-link star network.}
        \label{fig:three-link-star}
    \end{subfigure}
    \hfill
    % Right panel
    \begin{subfigure}[b]{0.24\textwidth}
        \centering
        \vspace{0pt}
        \resizebox{\linewidth}{!}{%
            % \begin{tikzpicture}
            %     \coordinate (C)  at (0,0);
            %     \coordinate (A1) at (-3,0);
            %     \coordinate (A2) at (3,0);

            %     % Channels
            %     \node[proc] (P1) at (-1.5,0) {$\mathcal P_1$};
            %     \node[proc] (P2) at (1.5,0) {$\mathcal P_2$};

            %     % Physical links
            %     \draw[line] (A1) -- (P1);
            %     \draw[line] (P1) -- (C);
            %     \draw[line] (C) -- (P2);
            %     \draw[line] (P2) -- (A2);

            %     % Central node
            %     \node[station] at (C) {};
            %     \node[center] at (C) {};
            %     \node[below=6pt] at (C) {$C$};

            %     % Peripheral monitors
            %     \node[station] at (A1) {};
            %     \node[endpoint] at (A1) {};
            %     \node[below=6pt] at (A1) {$N_1$};

            %     \node[station] at (A2) {};
            %     \node[endpoint] at (A2) {};
            %     \node[below=6pt] at (A2) {$N_2$};

            %     % State vectors
            %     \node[state] at (-3,-1.25) {
            %         $\displaystyle
            %         \begin{bmatrix}
            %             1\\
            %             1\\
            %             -1\\
            %             1
            %         \end{bmatrix}$
            %     };

            %     \node[state] at (0,-1.25) {
            %         $\displaystyle
            %         \begin{bmatrix}
            %             1\\
            %             q_{X1}\\
            %             -q_{Y1}\\
            %             q_{Z1}
            %         \end{bmatrix}$
            %     };

            %     \node[state] at (3,-1.25) {
            %         $\displaystyle
            %         \begin{bmatrix}
            %             1\\
            %             q_{X1}q_{X2}\\
            %             -q_{Y1}q_{Y2}\\
            %             q_{Z1}q_{Z2}
            %         \end{bmatrix}$
            %     };
            % \end{tikzpicture}%
            \begin{tikzpicture}[yscale=1.4]
    \coordinate (C)  at (0,-0.5);
    \coordinate (A1) at (-2.2,-0.5);
    \coordinate (A2) at (2.2,-0.5);

    % Channels
    \node[proc] (P1) at (-1.1,-0.5) {$\mathcal P_1$};
    \node[proc] (P2) at (1.1,-0.5) {$\mathcal P_2$};

    % Physical links
    \draw[line] (A1) -- (P1);
    \draw[line] (P1) -- (C);
    \draw[line] (C) -- (P2);
    \draw[line] (P2) -- (A2);

    % Central node
    \node[station] at (C) {};
    \node[center] at (C) {};
    \node[below=6pt] at (C) {$C$};

    % Peripheral monitors
    \node[station] at (A1) {};
    \node[endpoint] at (A1) {};
    \node[below=6pt] at (A1) {$N_1$};

    \node[station] at (A2) {};
    \node[endpoint] at (A2) {};
    \node[below=6pt] at (A2) {$N_2$};

    % State vectors
    \node[state] at (-2.2,-1.55) {
        $\displaystyle
        \begin{bmatrix}
            1\\
            1\\
            -1\\
            1
        \end{bmatrix}$
    };

    \node[state] at (0,-1.55) {
        $\displaystyle
        \begin{bmatrix}
            1\\
            q_{X,1}\\
            -q_{Y,1}\\
            q_{Z,1}
        \end{bmatrix}$
    };

    \node[state] at (2.2,-1.55) {
        $\displaystyle
        \begin{bmatrix}
            1\\
            q_{X,1}q_{X,2}\\
            -q_{Y,1}q_{Y,2}\\
            q_{Z,1}q_{Z,2}
        \end{bmatrix}$
    };
\end{tikzpicture}%
        }
        \caption{State evolution.}
        \label{fig:two-link-path}
    \end{subfigure}

    \caption{Three-link star network and direct \unicast{}
    transmission.
    (a) Three-link star network with peripheral monitors \(N_1,N_2,N_3\) (blue squares) and a central node \(C\) (black circle). 
    % Each link \(\ell\) is modeled by an unknown Pauli channel \(\mathcal P_\ell \). 
    % The monitors provide SPAM capabilities, while \(C\) performs prescribed operations without supplying measurement outcomes to the tomography procedure. 
    % The red, teal, and orange dashed lines represent the three end-to-end paths.
    The colored dashed lines represent the three end-to-end paths.
    (b) Two-link path \(N_1\!-\!C\!-\!N_2\).
        The column vectors are the restricted
        Pauli--Liouville representations of the shared state at the
        corresponding transmission stage.
        % By symmetry, the same protocol can be applied to the other
        % two two-link paths, \(N_1- C- N_3\) and
        % \(N_2- C- N_3\).
        }
    \label{fig:star-and-unicast}
\end{figure}

% We begin with direct \unicast{}~\cite{Pirandola_2019} transmission between peripheral monitors,
% where \unicast{} refers to single-path probing between one sender monitor and one receiver monitor in the peripheral.
We begin with direct \unicast{}~\cite{Pirandola_2019}, which probes a single path between two peripheral monitors.
% where one monitor acts as the sender and the other as the
% receiver.
The three-link star network contains three two-link paths, each for
one pair of monitors as in Fig.~\ref{fig:three-link-star}. 
Consider the path \(N_1\!-C\!-N_2\) shown in Fig.~\ref{fig:two-link-path}:
% The \unicast{} procedure is as follows:
monitor \(N_1\) prepares a Bell pair \(\ket{\Phi^+}\), retains one qubit locally,
and sends the other to \(N_2\) through the Pauli channel \(\mathcal P_1\),
the central node \(C\), and the Pauli channel \(\mathcal P_2\).
The resulting state shared by \(N_1\) and \(N_2\) is Bell diagonal.
% as shown in Fig.~\ref{fig:two-link-path}.

For each of the three paths,
$N_1\!-\!C\!-\!N_2$, $N_1\!-\!C\!-\!N_3$, and
$N_2\!-\!C\!-\!N_3$, the monitors repeat the \unicast{}
transmission independently three times to obtain three copies
of the corresponding Bell-diagonal source state, and then perform
the double-selection protocol in~\S\ref{subsec:doub}. The three
source states have the following restricted Pauli--Liouville
representations:
\begin{align}
        \plket{\rho_{12}}
         & =
        \begin{bmatrix}
            1               &
            q_{X,1}q_{X,2}  &
            -q_{Y,1}q_{Y,2} &
            q_{Z,1}q_{Z,2}
        \end{bmatrix}^{T},    \label{eq:direct-two-link-states1} \\
        \plket{\rho_{13}}
         & =
        \begin{bmatrix}
            1               &
            q_{X,1}q_{X,3}  &
            -q_{Y,1}q_{Y,3} &
            q_{Z,1}q_{Z,3}
        \end{bmatrix}^{T},    \label{eq:direct-two-link-states2}    \\
        \plket{\rho_{23}}
         & =
        \begin{bmatrix}
            1               &
            q_{X,2}q_{X,3}  &
            -q_{Y,2}q_{Y,3} &
            q_{Z,2}q_{Z,3}
        \end{bmatrix}^{T}.
    \label{eq:direct-two-link-states3}
\end{align}

Whenever the source state for distillation in~\eqref{eq:direct-two-link-states1},~\eqref{eq:direct-two-link-states2}  and~\eqref{eq:direct-two-link-states3} satisfies the fidelity condition of
Lemma~\ref{lem:double-selection-statistics},
the double-selection
statistics \emph{uniquely estimate} its nontrivial parameters. Thus, applying this
procedure to all three paths yields estimates of  \(\widehat{q_{P, \ell}q_{P,\ell'}}\)
for any \(P\in\{X,Y,Z\}\)
and \((\ell, \ell') \in \{(1,2), (1,3), (2,3)\}\).

% \begin{equation}
%     q_{P,1}q_{P,2},
%     \quad
%     q_{P,1}q_{P,3},
%     \quad
%     q_{P,2}q_{P,3},
%     \quad P\in\{X,Y,Z\}.
% \end{equation}

% Insert Fig.~\ref{fig:two-link-path} here.

\textbf{Identifiability challenge.}
For each $P\in\{X,Y,Z\}$, the double-selection statistics yield
estimates of the pairwise products
$q_{P,1}q_{P,2}$, $q_{P,1}q_{P,3}$, and $q_{P,2}q_{P,3}$,
each involving an even number of factors.
From these estimates, one can, for instance, estimate
the parameter $q_{P,1}$ as
$\pm\sqrt{
        \frac{
            \widehat{q_{P,1}q_{P,2}} \times \widehat{q_{P,1}q_{P,3}}
        }{
            \widehat{q_{P,2}q_{P,3}}
        }
    }$, with a sign ambiguity.
That is, there are two possible sign choices for each Pauli component,
across all three components giving up to eight choices in total.
This ambiguity suggests that this protocol alone cannot uniquely
identify all channels.

% To resolve this sign ambiguity, we introduce a
% \mergecast{} protocol in the following subsection,
% which  generates estimates involving
% all three links (i.e., products of an odd number of factors).
% By combining the estimates with the ones in \unicast{}, we resolve
% this sign ambiguity and uniquely estimate the channel parameters.\ml{maybe we can remove this paragraph?}

% In this scheme, only $\rho_{12}$ and $\rho_{13}$ are generated
% by direct transmission.
% For the remaining path $N_2\!-\!C\!-\!N_3$, we instead use
% undressed and Clifford-dressed \mergecast{} configurations,

% Instead, our protocol
% directly generates only \(\rho_{12}\) and \(\rho_{13}\).
% For the remaining path \(N_2\!-\!C\!-\!N_3\), we replace direct
% transmission with undressed and Clifford-dressed modified \mergecast{}
% configurations. 

\subsection{Distillation-Assisted \mergecast{}}
\label{subsec:mergecast-nt}
\begin{figure*}[tb]
    \centering
    \begin{tikzpicture}[
            x=1cm,
            y=1cm,
            font=\small,
            wire/.style={thick},
            region/.style={
                    draw,
                    dashed,
                    thick,
                    rounded corners=4pt,
                    fill=blue!20
                },
            gate/.style={
                    draw,
                    thick,
                    fill=white,
                    minimum width=0.7cm,
                    minimum height=0.45cm,
                    inner sep=3pt
                },
            distillation/.style={
                    draw,
                    thick,
                    rounded corners=4pt,
                    fill=orange!18,
                    minimum width=1.8cm,
                    minimum height=0.8cm,
                    align=center
                },
            boundary/.style={draw=red,dashed,thick},
            state/.style={
                    anchor=north,
                    font=\small,
                    inner sep=0pt
                },
            ent/.style={
                    thick,
                    decorate,
                    decoration={
                            snake,
                            amplitude=0.55mm,
                            segment length=1.4mm
                        }
                }
        ]

        % Preparation regions and central node.
        \draw[region] (-0.15,0.65) rectangle (0.85,1.35);
        \draw[region] (-0.15,-0.35) rectangle (0.85,0.35);
        \draw[region] (5.10,-0.35) rectangle (6.80,1.35);

        % Auxiliary qubit from N_1 through P_1.
        \draw[wire] (0.35,1.00) -- (6.30,1.00);
        \node[gate,rounded corners=6pt]
        at (0.35,1.00) {$\ket{0}$};
        \node[gate] at (3.00,1.00) {$\mathcal P_1$};

        % Bell pair prepared at N_2.
        \draw[wire] (-0.05,0.00) -- (0.10,0.00);
        \draw[ent] (0.10,0.00) -- (0.60,0.00);
        \filldraw[draw=black,fill=white,thick]
        (0.10,0.00) circle (0.045);
        \filldraw[draw=black,fill=white,thick]
        (0.60,0.00) circle (0.045);
        \node[font=\scriptsize] at (0.35,-0.22)
        {$\ket{\Phi^+}$};

        % Traveling Bell qubit.
        \draw[wire] (0.60,0.00) -- (11.10,0.00);
        \node[gate] at (3.00,0.00) {$\mathcal P_2$};
        \node[gate] at (9.00,0.00) {$\mathcal P_3$};

        % CNOT at C: auxiliary control, traveling Bell qubit target.
        \fill (5.65,1.00) circle (2.2pt);
        \draw[thick] (5.65,1.00) -- (5.65,0.00);
        \draw[thick] (5.65,0.00) circle (0.105);
        \draw[thick] (5.65,-0.105) -- (5.65,0.105);
        \draw[thick] (5.545,0.00) -- (5.755,0.00);

        % Discard the auxiliary qubit.
        \draw[thick,->] (6.30,1.00) -- (6.30,0.48);
        \node[font=\scriptsize] at (6.30,0.28) {discard};

        % Node labels.
        \node at (0.35,1.65) {$N_1$};
        \node at (0.35,-0.60) {$N_2$};
        \node at (5.95,-0.60) {$C$};

        % Transmission slices.
        \foreach \x/\stage in {1.5/1,4.5/2,7.5/3,10.5/4}{
                \draw[boundary] (\x,-0.40) -- (\x,1.45);
                \node at (\x,1.65) {$\stage$};
            }

        % Bell-pair vectors in the ordered basis (II,XX,YY,ZZ).
        \node[state] at (1.5,-0.45) {
            $\begin{bmatrix}
                    1  \\
                    1  \\
                    -1 \\
                    1
                \end{bmatrix}$
        };

        \node[state] at (4.5,-0.45) {
            $\begin{bmatrix}
                    1        \\
                    q_{X,2}  \\
                    -q_{Y,2} \\
                    q_{Z,2}
                \end{bmatrix}$
        };

        \node[state] at (7.5,-0.45) {
            $\begin{bmatrix}
                    1               \\
                    q_{X,2}         \\
                    -q_{Z,1}q_{Y,2} \\
                    q_{Z,1}q_{Z,2}
                \end{bmatrix}$
        };

        \node[state] at (10.5,-0.45) {
            $\begin{bmatrix}
                    1                      \\
                    q_{X,2}q_{X,3}         \\
                    -q_{Z,1}q_{Y,2}q_{Y,3} \\
                    q_{Z,1}q_{Z,2}q_{Z,3}
                \end{bmatrix}$
        };

        % Three independent preparations supply the distillation input.
        \node[font=\scriptsize,align=center] at (11.75,0.90)
        {Repeat preparation\\three times};

        \node[distillation] (DS) at (13.15,0.00)
        {Double\\selection};

        \draw[wire,->] (11.10,0.00) -- (DS.west)
        node[midway,above=4pt,font=\scriptsize]
        {$\bigl(\rho_{\text{m,}23}\bigr)^{\otimes3}$};

        \node[font=\scriptsize,below=6pt] at (DS.south)
        {$N_2\leftrightarrow N_3$ (LOCC)};

        % Conditionally retained output pair.
        \draw[wire,->] (DS.east) -- (15.35,0.00)
        node[midway,above=4pt,font=\scriptsize]
        {$\rho_{\text{m},23}^{\mathrm{out}}$};

    \end{tikzpicture}

    \caption{
        \mergecast{} followed by the double-selection protocol.
        Slices 1--4 illustrate the entanglement-generation procedure, adapted
        from \mergecast{} in
        \cite{wang2025quantumnetworktomographygeneral}.
        The column vectors give the restricted Pauli--Liouville
        representations of the Bell-diagonal state.
        The preparation is repeated independently three times, after which
        monitors \(N_2\) and \(N_3\) perform the double-selection protocol to
        distill a retained entangled pair and estimate the input state
        parameters from the measurement statistics.
    }
    \label{fig:modified-mergecast}
\end{figure*}
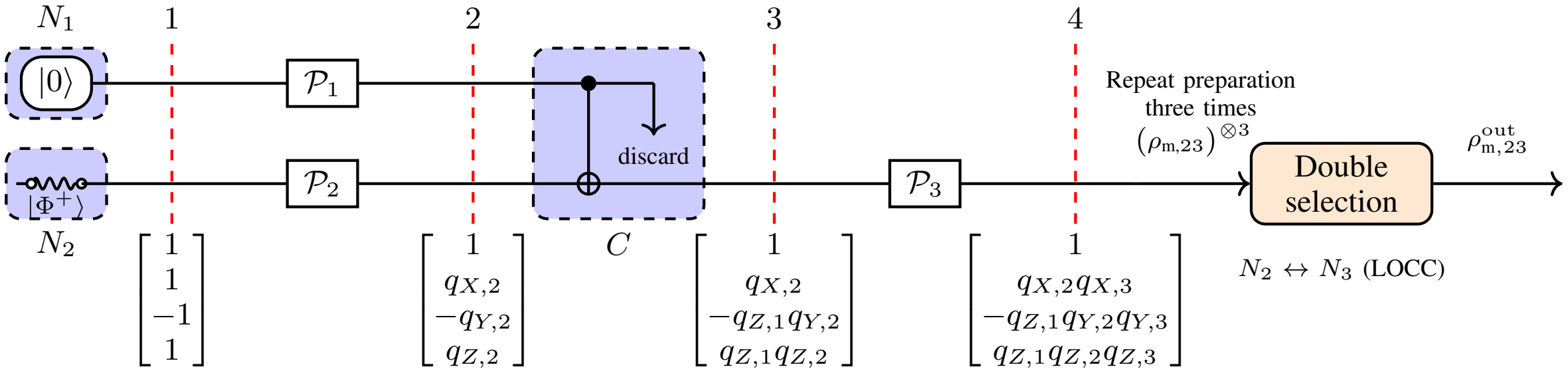

 Fig.~\ref{fig:modified-mergecast} illustrates the \mergecast{}
protocol~\cite{wang2025quantumnetworktomographygeneral}, which yields
products of the corresponding Pauli-channel eigenvalues across all
three links.
We apply this protocol to the path $N_2\!-\!C\!-\!N_3$
and then use the double-selection protocol to estimate
the $Z$ component of the source state, as follows.
\begin{enumerate}
    \item Node \(N_2\) prepares \(\ket{\Phi^+}\), retains one qubit,
          and sends the other to \(C\) through \(\mathcal P_2\). Meanwhile,
          \(N_1\) sends an auxiliary qubit in \(\ket{0}\) to \(C\) through
          \(\mathcal P_1\).

    \item Node \(C\) applies a CNOT with the auxiliary qubit as the
          control and the Bell-pair qubit as the target. It then traces out (i.e., discards)
          the control and forwards the target to \(N_3\) through
          \(\mathcal P_3\).
    \item After generating three independent copies from repeating steps 1 and 2, nodes \(N_2\) and
          \(N_3\) perform the double-selection protocol.
\end{enumerate}

Before distillation, the source state shared by \(N_2\) and \(N_3\) is
\begin{equation}
    \plket{\rho_{\text{m},23}}
    =
    \begin{bmatrix}
        1                      \ \
        q_{X,2}q_{X,3}         \ \
        -q_{Z,1}q_{Y,2}q_{Y,3} \ \
        q_{Z,1}q_{Z,2}q_{Z,3}
    \end{bmatrix}^{ T}.
    \label{eq:mergecast-undressed-state}
\end{equation}

By Observation~\ref{lem3}, the double-selection
statistics yield estimates of $q_{Z,1}q_{Z,2}q_{Z,3}$ without any fidelity constraint.
Combining the resulting estimate of
$q_{Z,1}q_{Z,2}q_{Z,3}$ with the previously obtained estimate
of $q_{Z,1}q_{Z,2}$ gives
\(
\widehat{q}_{Z,3}
\coloneqq
\frac{
    \widehat{q_{Z,1}q_{Z,2}q_{Z,3}}
}{
    \widehat{q_{Z,1}q_{Z,2}}
}.
\)
This illustrates how combining the estimates from the two protocols
resolves the sign ambiguity.

% The double-selection statistics determine the three-link correlation
% \(q_{Z,1}q_{Z,2}q_{Z,3}\). Combining it with the pairwise correlations
% obtained from direct distillation gives
% \begin{equation}
% \begin{aligned}
%     q_{Z,1}
%     &=
%     \frac{
%         (q_{Z,1}q_{Z,2})(q_{Z,1}q_{Z,3})
%     }{
%         q_{Z,1}q_{Z,2}q_{Z,3}
%     },\\
%     q_{Z,2}
%     &=
%     \frac{
%         q_{Z,1}q_{Z,2}q_{Z,3}
%     }{
%         q_{Z,1}q_{Z,3}
%     },\\
%     q_{Z,3}
%     &=
%     \frac{
%         q_{Z,1}q_{Z,2}q_{Z,3}
%     }{
%         q_{Z,1}q_{Z,2}
%     }.
% \end{aligned}
% \end{equation}

To estimate the remaining parameters
\(q_{X,\ell}\) and \(q_{Y,\ell}\), we need to access correlations
in other Pauli bases. We achieve this through channel dressing,
as described below.

% \begin{remark}[Fidelity inefficiency of the \mergecast{} protocol]
%     Although this \mergecast{} operation may
%     reduce the fidelity of the final source state in~\eqref{eq:mergecast-undressed-state} shared by nodes \(N_2\) and \(N_3\) compared with state~\eqref{eq:direct-two-link-states3}, it
%     provides information that cannot be obtained from \unicast{} and resolve the sign ambiguity issue.
%     In other words, it trades some end-to-end
%     fidelity for the identifiability.
% \end{remark}

\subsection{Clifford-Dressed Pauli Channels}
\label{subsec:Clifford-dressing}

\begin{figure}[tb]
    \centering
    \resizebox{\columnwidth}{!}{%
        \begin{tikzpicture}[
                x=1cm,
                y=1cm,
                font=\small,
                wire/.style={draw=black,thick},
                gate/.style={
                        draw=black,
                        thick,
                        fill=white,
                        minimum width=0.62cm,
                        minimum height=0.48cm,
                        inner sep=1pt
                    },
                widegate/.style={gate,minimum width=0.86cm}
            ]

            % Link 1 remains undressed.
            \draw[wire,-] (0.15,1.25) -- (3.25,1.25);
            \node[gate] at (1.80,1.25) {$\mathcal P_\ell$};
            \node[anchor=west] at (3.75,1.25) {
                $\left.R_{\mathcal I\otimes\mathcal P_\ell}\right|_{\mathcal S_B}
                    =\operatorname{diag}(1,q_{X,\ell},q_{Y,\ell},q_{Z,\ell})$
            };

            % Apply (SHS)^\dagger before P_2 and SHS after P_2.
            \draw[wire,-] (0.15,0.35) -- (3.25,0.35);
            \node[widegate] at (0.65,0.35) {$(HSH)^\dagger$};
            \node[gate] at (1.80,0.35) {$\mathcal P_\ell$};
            \node[widegate] at (2.95,0.35) {$HSH$};
            \node[anchor=west] at (3.75,0.35) {
                $\left.R_{\mathcal I\otimes\mathcal P_\ell^{(HSH)}}\right|_{\mathcal S_B}
                    =\operatorname{diag}(1,q_{X,\ell},q_{Z,\ell},q_{Y,\ell})$
            };

            % Apply S^\dagger before P_3 and S after P_3.
            \draw[wire,-] (0.35,-0.55) -- (3.25,-0.55);
            \node[widegate] at (0.65,-0.55) {$H^\dagger$};
            \node[gate] at (1.80,-0.55) {$\mathcal P_\ell$};
            \node[widegate] at (2.95,-0.55) {$H$};
            \node[anchor=west] at (3.75,-0.55) {
                $\left.R_{\mathcal I\otimes\mathcal P_\ell^{(H)}}\right|_{\mathcal S_B}
                    =\operatorname{diag}(1,q_{Z,\ell},q_{Y,\ell},q_{X,\ell})$
            };

        \end{tikzpicture}%
    }
\caption{
    Uniform Clifford dressings used in the modified
    \mergecast{} configurations. The rows show the undressed
    channel $\mathcal P_\ell$, the $HSH$-dressed channel
    $\mathcal P_\ell$, and the $H$-dressed channel $\mathcal P_\ell$,
    respectively. 
}
    \label{fig:pauli-channel-dressing}
\end{figure}
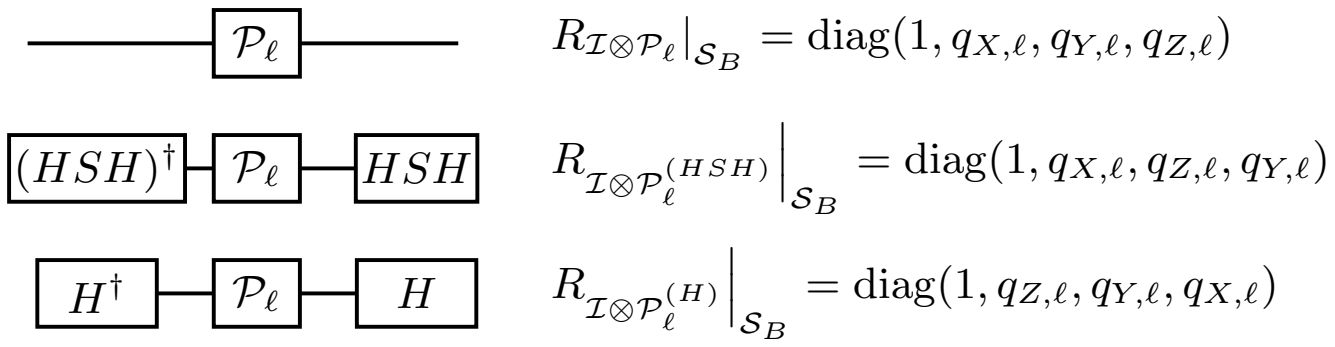
We adapt the channel-dressing technique of Wang et al.~\cite{wang2025quantumnetworktomographygeneral} to the
\mergecast{} protocol.
Specifically, in Fig.~\ref{fig:modified-mergecast},
we apply uniform Clifford
dressings in Fig.~\ref{fig:pauli-channel-dressing} to all three channels in the distillation-assisted \mergecast{} protocol.
Dressing the channels is equivalent to changing
    input and output bases of the channels, providing the statistics for estimating other channel parameters.

The dressing uses the Hadamard gate \(H\) and phase gate \(S\).
Both are Clifford gates, which bijectively map Pauli operators to Pauli
operators up to a sign under
conjugation~\cite{Gottesman1998Heisenberg}. 
We use the Clifford gates \(H\) and \(HSH\) to define
\begin{equation}
\begin{aligned}
\mathcal P_\ell^{(HSH)}
&\coloneqq HSH\circ\mathcal P_\ell\circ (HSH)^\dagger,\mathcal P_\ell^{(H)}
\coloneqq H\circ\mathcal P_\ell\circ H^\dagger.
\end{aligned}
\label{eq:dressed-pauli-channels}
\end{equation}
The $H$ dressing exchanges the $X$ and $Z$ eigenvalues,
whereas the $HSH$ dressing exchanges the $Y$ and
$Z$ eigenvalues. 

Replacing \(\mathcal P_\ell\) with these dressed
channels in Fig.~\ref{fig:pauli-channel-dressing} in the distillation-assisted \mergecast{} protocol produces
\begin{align}
    \plket{\rho^{(1)}_{\mathrm d,23}}
    &= [1\ \ q_{Z,2}q_{Z,3}\ \
        -q_{X,1}q_{Y,2}q_{Y,3}\
\        q_{X,1}q_{X,2}q_{X,3}]^{T}, \nonumber\\
    \plket{\rho^{(2)}_{\mathrm d,23}}
    &= [1\ \ q_{X,2}q_{X,3}\
    \    -q_{Y,1}q_{Z,2}q_{Z,3}\
       \ q_{Y,1}q_{Y,2}q_{Y,3}]^{T}.
\end{align}
By Observation~\ref{lem3}, the double-selection
statistics  determine the
 $Z$ coefficients of \(\rho^{(1)}_{\text{d},23}\) and  \(\rho^{(2)}_{\text{d},23}\).
In particular, the  last  coefficient of each state  helps   determine the signs of  \(q_{X,\ell}\) and \(q_{Y,\ell}\).
Together with the \unicast{} and undressed \mergecast{} measurements,
they enable the complete channel estimation described next.

\subsection{Link-Parameter Estimation}
\label{linkpa} 
\paragraph{Joint-Coincidence Estimator (\jce{})}
Under Assumption~\ref{ass:fidelity-condition} on source-state fidelity, \jce{} combines the estimates obtained from the five configurations
to estimate the individual channel parameters.

By Lemma~\ref{lem:double-selection-statistics}, the double-selection
statistics for the directly generated states $\rho_{12}$ and
$\rho_{13}$ yield estimates $\widehat{\pi}_{12}^{(P)}$ and
$\widehat{\pi}_{13}^{(P)}$ of the pairwise products
$\pi_{12}^{(P)}\coloneqq q_{P,1}q_{P,2}$ and
$\pi_{13}^{(P)}\coloneqq q_{P,1}q_{P,3}$, for
$P\in\{X,Y,Z\}$. By Observation~\ref{lem3}, the statistics for
$\rho_{\text{m},23}$, $\rho^{(1)}_{\text{d},23}$  and $\rho^{(2)}_{\text{d},23}$ yield estimates
 $\widehat{\tau}_P$ of the three channel-parameter products
$\tau_P\coloneqq q_{P,1}q_{P,2}q_{P,3}$ for
$P\in\{X,Y,Z\}$.
Combining these estimates, we define
\begin{align}
    \widehat{q}_{P,1}
    &\coloneqq
    \frac{\widehat{\pi}_{12}^{(P)}
          \widehat{\pi}_{13}^{(P)}}{\widehat{\tau}_P},
    &
    \widehat{q}_{P,2}
    &\coloneqq
    \frac{\widehat{\tau}_P}{\widehat{\pi}_{13}^{(P)}},
    &
    \widehat{q}_{P,3}
    &\coloneqq
    \frac{\widehat{\tau}_P}{\widehat{\pi}_{12}^{(P)}}
    \label{eq:z-parameter-reconstruction}
\end{align}
To summarize, \eqref{eq:z-parameter-reconstruction} give estimates
of all link parameters, which establishes the
following identifiability result.

\begin{theorem}[Estimation with a fidelity assumption]
\label{cor:three-link-identifiability}
Under Assumption~\ref{ass:fidelity-condition}, all PTM
eigenvalues of three Pauli channels are uniquely
identifiable from double-selection statistics through
~\eqref{eq:z-parameter-reconstruction}, by combining \unicast{} configurations with
undressed and uniformly Clifford-dressed \mergecast{} configurations.
\end{theorem}

The fidelity assumption can be relaxed when estimating
$q_{Z,1}$, $q_{Z,2}$, and $q_{Z,3}$, as follows.

\begin{observation}[Estimation of the link parameters $q_{Z,\ell}$]
\label{obs:z-link-reconstruction}
The exact
$Z$-basis coincidence probabilities obtained from
$\rho_{12}$, $\rho_{13}$, and $\rho_{\text{m,}23}$ uniquely
determine $q_{Z,1}$, $q_{Z,2}$, and $q_{Z,3}$ without
Assumption~\ref{ass:fidelity-condition}.
The corresponding estimators are given by~\eqref{eq:z-parameter-reconstruction}  with $P=Z$.
\end{observation}

Indeed, Observation~\ref{lem3} allows the products
$q_{Z,1}q_{Z,2}$, $q_{Z,1}q_{Z,3}$, and
$q_{Z,1}q_{Z,2}q_{Z,3}$ to be estimated from the
corresponding $Z$-basis measurement statistics alone.
These products suffice to estimate all three $q_{Z,\ell}$.

\paragraph{Marginal-Coincidence Estimator (\mce{})}
Building on Observation~\ref{obs:z-link-reconstruction},
\mce{} removes the source-state fidelity requirement.
We retain the reconstruction formula in
\eqref{eq:z-parameter-reconstruction} to estimate
$q_{P,\ell}$ for each $P\in\{X,Y,Z\}$.
The required pairwise and three-link product estimates are
obtained from the $Z$-basis marginal coincidence statistics
after applying a uniform Clifford dressing in Fig.~\ref{fig:pauli-channel-dressing}  to all channels
in each configuration. 

Unlike \jce{}, which applies uniform Clifford dressings only
to the distillation-assisted \mergecast{} configurations,
\mce{} applies them to both the distillation-assisted
\unicast{} and \mergecast{} configurations. For each target
Pauli component $P\in\{X,Y,Z\}$, we repeat the two
\unicast{} configurations and the \mergecast{} configuration,
applying the same dressing to every channel involved in each
configuration. The resulting $Z$-basis marginal coincidence
statistics yield estimates $\widehat{\pi}_{12}^{(P)}$,
$\widehat{\pi}_{13}^{(P)}$, and $\widehat{\tau}_P$ of
$q_{P,1}q_{P,2}$, $q_{P,1}q_{P,3}$, and
$q_{P,1}q_{P,2}q_{P,3}$, respectively. These estimates do not require a
fidelity condition. Substituting them into
\eqref{eq:z-parameter-reconstruction} for each
$P\in\{X,Y,Z\}$ gives the \mce{} estimates of all nine
channel parameters.

\begin{theorem}[Estimation without a fidelity assumption]
        \label{thm:reconstruction-without-fidelity}
        Even without Assumption~\ref{ass:fidelity-condition}, all
        PTM eigenvalues of these three Pauli channels in the star network remain uniquely
        identifiable from double-selection statistics  via~\eqref{eq:z-parameter-reconstruction}  by combining
        Clifford dressing with the distillation-assisted \unicast{} and \mergecast{} protocols.
    \end{theorem}

The two estimators establish identifiability under different conditions and exhibit a trade-off between estimation efficiency and applicability. \jce{} exploits joint $X/Z$ coincidence statistics and  Clifford dressing to estimate all nine channel parameters using 5  configurations, but requires the source-state fidelity condition $F>1/2$. In contrast, \mce{} relies only on $Z$-basis coincidence statistics and uniform Clifford dressing, removing the fidelity requirement at the cost of more configurations. Thus, \jce{} is more estimation-efficient in terms of configurations and measurements per round when the fidelity condition holds, whereas \mce{} offers broader applicability without this condition. 
% The statistical efficiency of the two estimators under equal measurement budgets is further evaluated in \S~\ref{sec:numerical-experiments}.

% Copy this section into the manuscript, or use \input{...}.
% Required in the manuscript preamble:
% \usepackage{amsmath,amssymb,graphicx,booktabs,tikz,placeins}
% \usetikzlibrary{arrows.meta}
% Put the accompanying figures directory beside the main manuscript.

\section{Numerical Experiments}
\label{sec:numerical-experiments}

We evaluate the proposed distillation-assisted QNT framework through
quantum circuit simulations using
Qiskit~\cite{javadiabhari2024quantumcomputingqiskit}.
Estimation accuracy is quantified by the mean squared error (MSE)
of the estimated Pauli-channel parameters, averaged over 1,000
independent trials.
The measurement budget counts all measured qubits, including those
measured in rejected distillation attempts.
For \jce{} and \mce{}, these measurements are part of distillation;
for the baseline protocols, they are dedicated to tomography.
Thus, ``free distillation measurement'' refers to distillation
records reused for tomography without additional measurements.

In \S\ref{subsec:star-experiments}, we first compare \jce{} and
\mce{} in a three-link star network.
We then benchmark their estimation accuracy against
\mergecast~\cite{wang2025quantumnetworktomographygeneral},
which supports general Pauli-channel tomography, and
Multicast~\cite{Andrade2024QNT}, which addresses
depolarizing-channel tomography subject to identifiability conditions.
We also examine the number of retained entangled pairs with improved
fidelity to demonstrate the dual functionality of the proposed methods.
Finally, in \S\ref{sub2}, we apply \jce{} to the six-link network
in Fig.~\ref{fig:triangle-leaf-network} to evaluate its applicability
beyond the three-link star topology.

\subsection{Performance in a Three-Link Star Network}
\label{subsec:star-experiments}

\textbf{Network setting.}
% For simplicity of presentation, 
We consider a three-link star network in which each link is simulated by a depolarizing channel with \(q_{X,\ell}=q_{Y,\ell}=q_{Z,\ell}\). The channel parameters are \(q_{P,1}=0.88\), \(q_{P,2}=0.86\), and \(q_{P,3}=0.84\) for links 1, 2, and 3, respectively.

\begin{figure}[tb]
\centering
\begin{subfigure}[t]{0.24\textwidth}
    \centering
        \includegraphics[width=\linewidth]
    {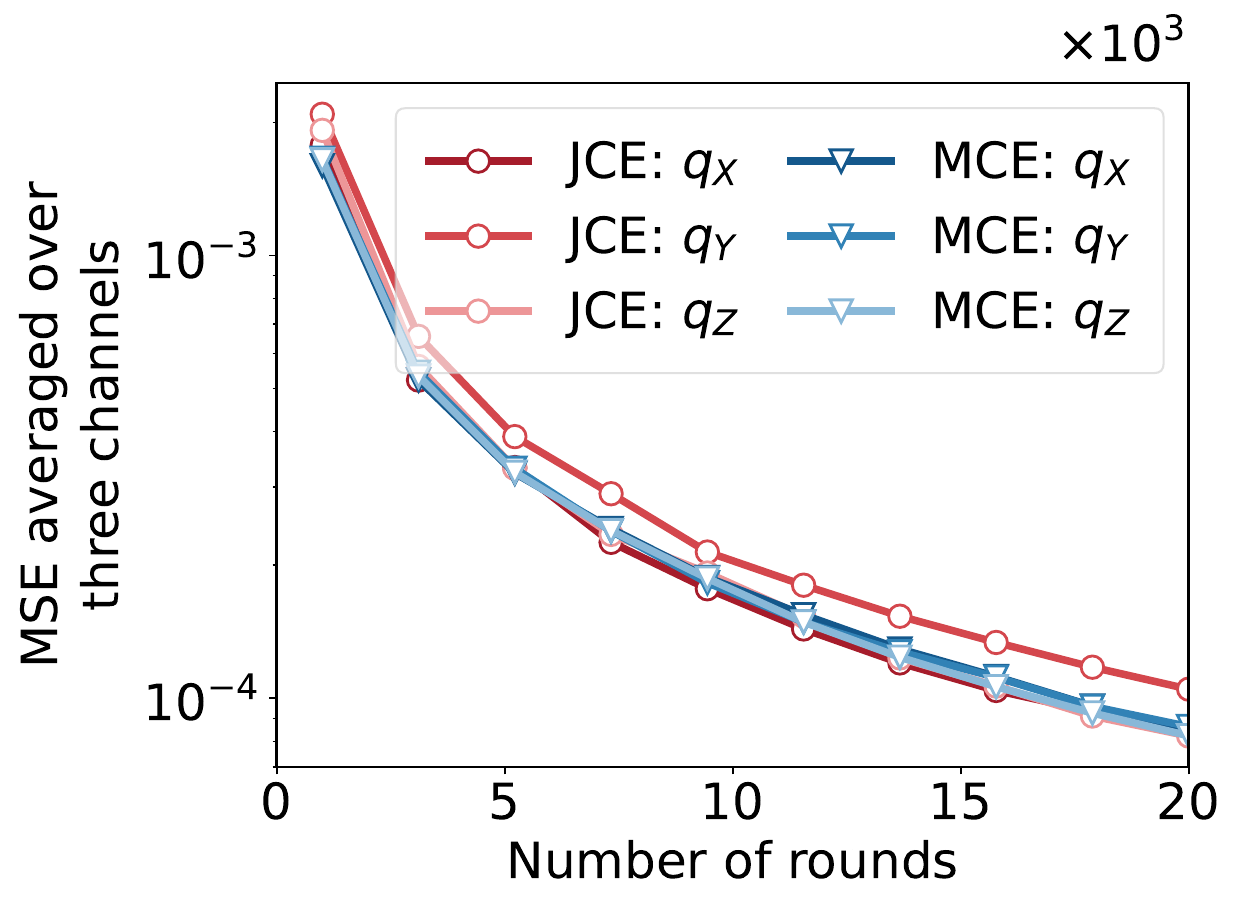}
    \caption{Equal round counts.}
    \label{fig:estimators-equal-rounds}
\end{subfigure}
\hfill
\begin{subfigure}[t]{0.24\textwidth}
    \centering
    \includegraphics[width=\linewidth]
    {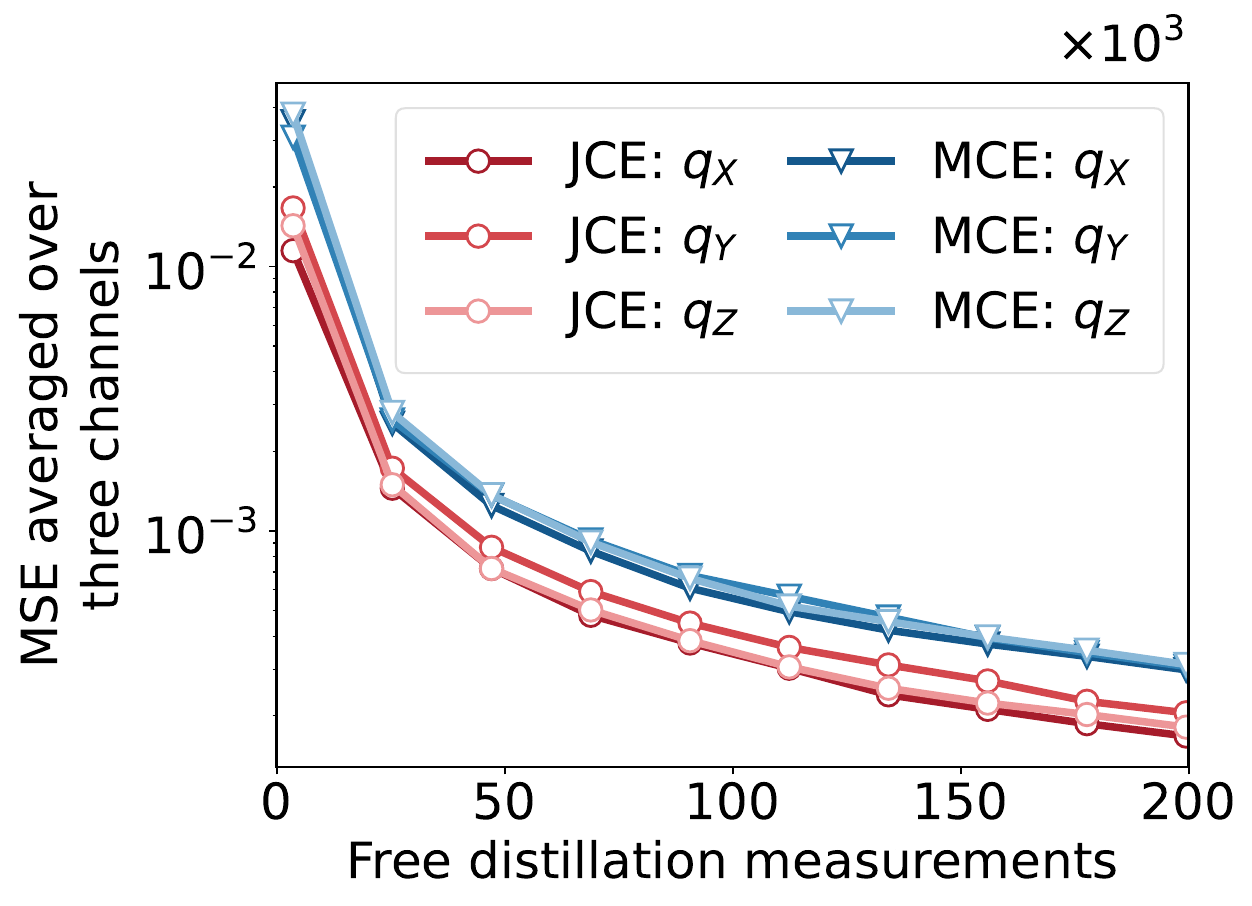}
    \caption{Equal measurement budgets.}
    \label{fig:estimators-equal-configurations}
\end{subfigure}\hfill
\begin{subfigure}[t]{0.24\textwidth}
    \centering
    \includegraphics[width=\linewidth]
    {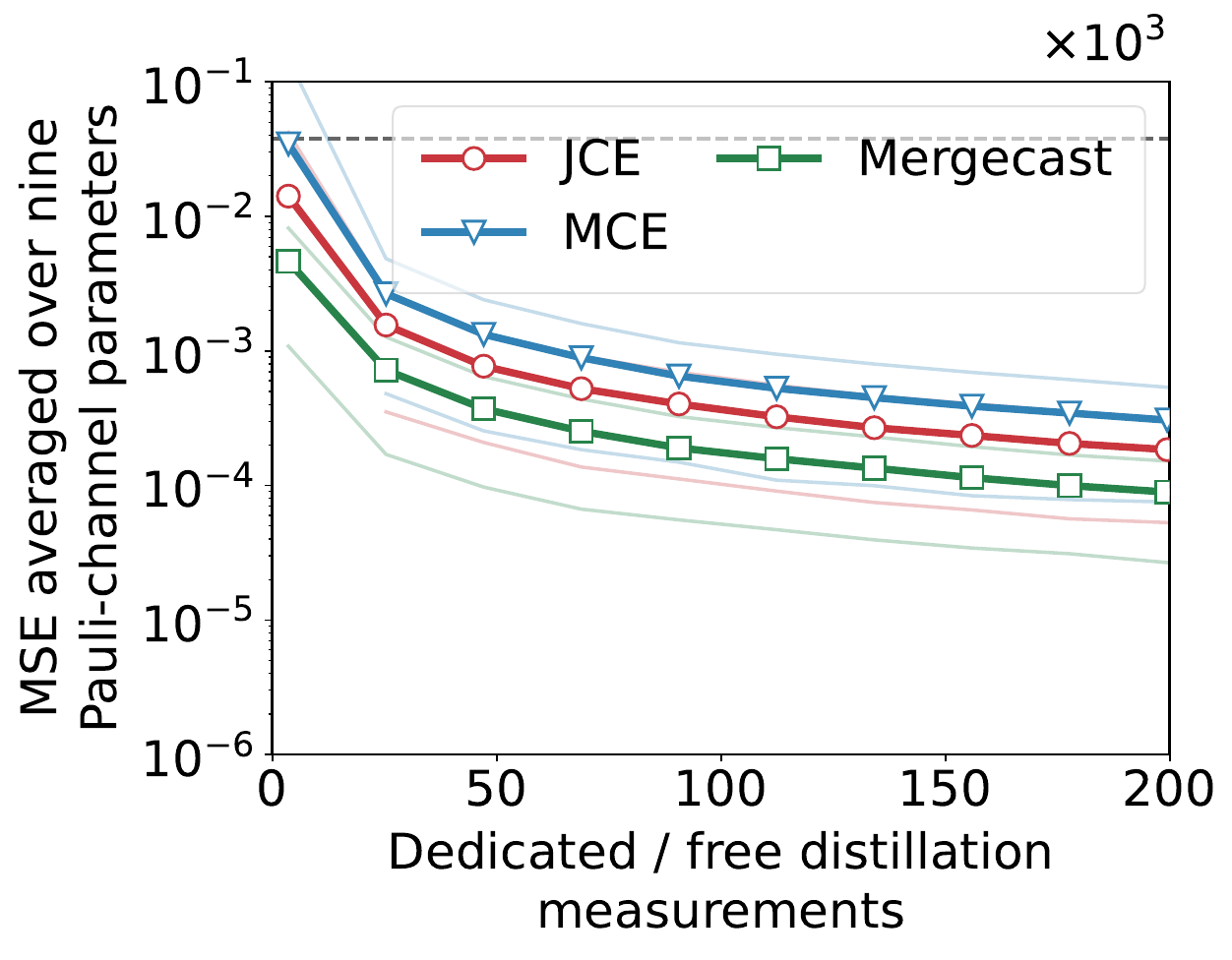}
    \caption{Unknown depolarizing structure.}
    \label{fig:star-without-depolarizing-prior}
\end{subfigure}
\hfill
\begin{subfigure}[t]{0.24\textwidth}
    \centering
    \includegraphics[width=\linewidth]
    {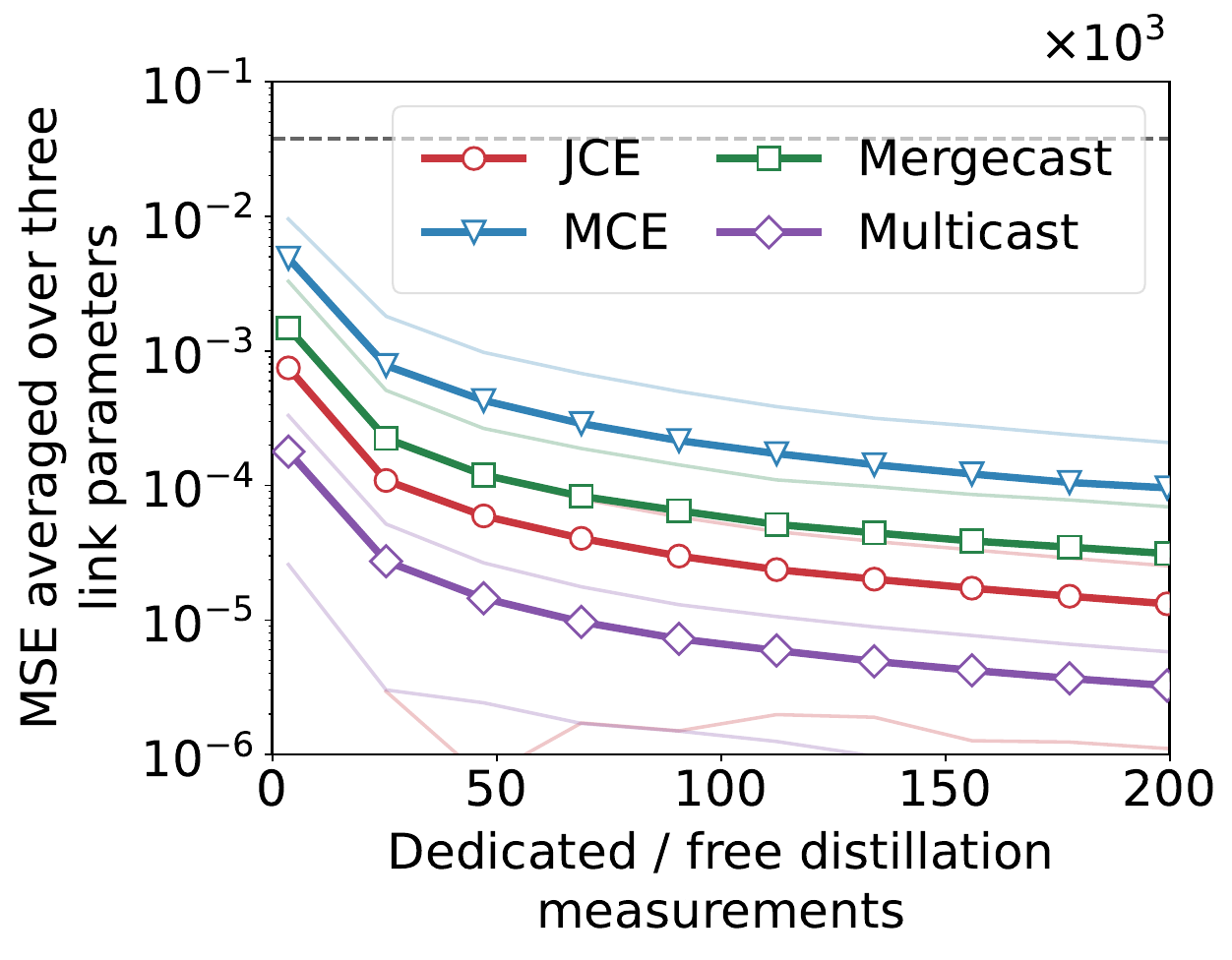}
    \caption{Known depolarizing structure.}
    \label{fig:mergecast-measured-budget}
\end{subfigure}

\caption{Tomography performance in the three-link star network.
(a) Component-wise MSE at equal round counts.
(b) Component-wise MSE at equal measurement budgets.
Errors in (a) and (b) are averaged over the three links.
(c) Comparison of \jce{}, \mce{}, and \mergecast{}
without knowledge of the depolarizing structure.
(d) Comparison of \jce{}, \mce{}, \mergecast{}, and Multicast
with knowledge of the depolarizing structure.
Methods in (c) and (d) are compared at equal measurement budgets,
with MSE averaged over the nine Pauli-channel parameters.
Light curves in (c) and (d) indicate the mean plus or minus
one standard deviation; horizontal dashed lines mark
the common zero-data reference MSE.}
\label{fig:star-tomography-comparisons}
\end{figure}

\textbf{Evaluation 1 (Accuracy comparison of \jce{} and \mce{}).}
Figs.~\ref{fig:estimators-equal-rounds}
and~\ref{fig:estimators-equal-configurations} compare
the component-wise MSEs of \jce{} and \mce{}.
For each Pauli component $P\in\{X,Y,Z\}$, we compute
\(
    \operatorname{MSE}_{P}
    =
    \frac{1}{3}
    \sum_{\ell=1}^{3}
    \left(
        \widehat{q}_{P,\ell}-q_{P,\ell}
    \right)^2.
    \)

\begin{table}[tb]
    \centering
    \caption{Resource requirements of \jce{} and \mce{}.
    Per-round counts include all configuration executions,
    regardless of distillation success.}
    \label{tab:jce-mce-resources}
    \small
    \setlength{\tabcolsep}{4pt}
    \begin{tabular}{ccc}
        \toprule
        Resource & \jce{} & \mce{} \\
        \midrule
        Configurations per round & 5 & 9 \\
        Measured qubits per round & 20 & 36 \\
        Centrally discarded qubits per round & 9 & 9 \\
        Measured + centrally discarded per round & 29 & 45 \\
        \midrule
        Rounds at measurement budget $B$
        & $B/20$ & $B/36$ \\
        \bottomrule
    \end{tabular}
\end{table}

At equal round counts,
Fig.~\ref{fig:estimators-equal-rounds} shows that
\mce{} achieves lower $\operatorname{MSE}_Y$ than \jce{},
while their $\operatorname{MSE}_X$ and $\operatorname{MSE}_Z$
values are comparable.
Table~\ref{tab:jce-mce-resources} shows that each round uses
36 measurements for \mce{} and 20 for \jce{}, giving \mce{}
a measurement budget equal to $9/5$ times that of \jce{}.
In \jce{}, the $Y$ eigenvalue products are inferred
from the $X$- and $Z$-basis marginal and joint coincidence
statistics using Lemma~\ref{lem:double-selection-statistics}.
By contrast, \mce{} estimates these products from $Z$-basis
marginal coincidence statistics after uniform Clifford dressing,
without using the joint $X/Z$ coincidence probability. This may
reduce error propagation and help explain the lower
$\operatorname{MSE}_Y$ achieved by \mce{}.

At equal measurement budgets,
Fig.~\ref{fig:estimators-equal-configurations} shows
that \jce{} achieves lower $\operatorname{MSE}_X$,
$\operatorname{MSE}_Y$, and $\operatorname{MSE}_Z$
than \mce{}.
\mce{} divides its measurement budget among separate
estimates of the three Pauli components, leaving
fewer samples available for each component.
\jce{} uses marginal and joint coincidence statistics
from the same measurement records to estimate multiple
components.
This more efficient use of the available samples helps
explain its higher accuracy in this setting.

Table~\ref{tab:three-methods-mean-retained-pairs} shows that
\mce{} retains more fidelity-improved pairs overall,
including more pairs in the two higher output-fidelity groups,
whereas \jce{} retains more pairs in the lowest output-fidelity
group. The theoretical input and conditional output fidelities
are identical for the two methods.

These results illustrate a trade-off between estimation accuracy
and distillation yield. In addition, \mce{} remains applicable
without the source-state fidelity condition required by \jce{}.

\textbf{Evaluation 2 (Performance without  knowledge of the depolarizing structure).}
In Fig.~\ref{fig:star-without-depolarizing-prior},
\jce{}, \mce{}, and \mergecast{} estimate all nine parameters
$\{q_{P,\ell}:P\in\{X,Y,Z\},\,\ell\in\{1,2,3\}\}$
without knowledge of the depolarizing structure.

Fig.~\ref{fig:star-without-depolarizing-prior} shows that the MSE defined in~\eqref{22} decreases as the measurement
budget increases.
\mergecast{} achieves the lowest MSE, followed by \jce{} and \mce{}.
A possible explanation for this phenomenon is that the measurement probabilities used in \mergecast{} depend linearly on parameters such as \(q_{Z,1}q_{Z,2}\). By contrast, \jce{} and \mce{} estimate channel parameters from double-selection statistics through nonlinear transformations, such as taking square or cube roots, which may amplify statistical fluctuations.

% \jce{} and \mce{} also use their measurement records
% for distillation and retain fidelity-improved entangled
% pairs, as reported in Table~\ref{tab:three-methods-mean-retained-pairs}.
% By contrast, \mergecast{} is used here for tomography and
% does not produce distilled output pairs.
% Required packages: \usepackage{booktabs,threeparttable}
% Table fragment; requires \usepackage{booktabs}.
\begin{table}
\centering
\caption{Mean number of retained Bell-diagonal states with \emph{improved
fidelity} at 199,440 measurements.
% The input fidelity $F_{\text{in}}$ and output fidelity $F_{\text{out}}$ are theoreticalvalues.
}

\label{tab:three-methods-mean-retained-pairs}
\small
\setlength{\tabcolsep}{4pt}
\begin{tabular}{cccc}
\toprule
$F_{\mathrm{in}}$ & $F_{\mathrm{out}}$ & \jce{} & \mce{} \\
\midrule
 0.817600 & 0.901788 & 6,082 &10,139 \\
 0.804400 & 0.891105 & 5,868 & 9,778 \\
0.748456 & 0.843859 & 15,226 & 8,459 \\
\midrule
\multicolumn{2}{c}{Total} & 27,176 & 28,376 \\
\bottomrule
\end{tabular}
\end{table}

\textbf{Evaluation 3 (Performance with knowledge of the
depolarizing structure).}
In Fig.~\ref{fig:mergecast-measured-budget}, each method
estimates the three link parameters
$(q_{P,1},q_{P,2},q_{P,3})$ using maximum likelihood estimation with knowledge of the
depolarizing structure.

For the adapted \jce{} and \mce{}, each round uses the
configurations $\rho_{12}$, $\rho_{13}$, and
$\rho_{\mathrm m,23}$ defined in
~\eqref{eq:direct-two-link-states1},~\eqref{eq:direct-two-link-states2} and
\eqref{eq:mergecast-undressed-state}, requiring 12
measurements in total.
Each \mergecast{} round uses $3$ measurements, while each
Multicast probe uses $2$.

Fig.~\ref{fig:mergecast-measured-budget} shows that Multicast achieves the lowest MSE, while \jce{} outperforms
\mergecast{} and \mce{} in this setting.
We speculate that the advantages of Multicast and \jce{}
are partly attributable to their use of joint measurement
statistics.
Compared with \jce{}, the Multicast outcome probabilities depend linearly on
the  products of link parameters, which may help explain its superior
performance.

\subsection{Extension to a General Network}
\label{sub2}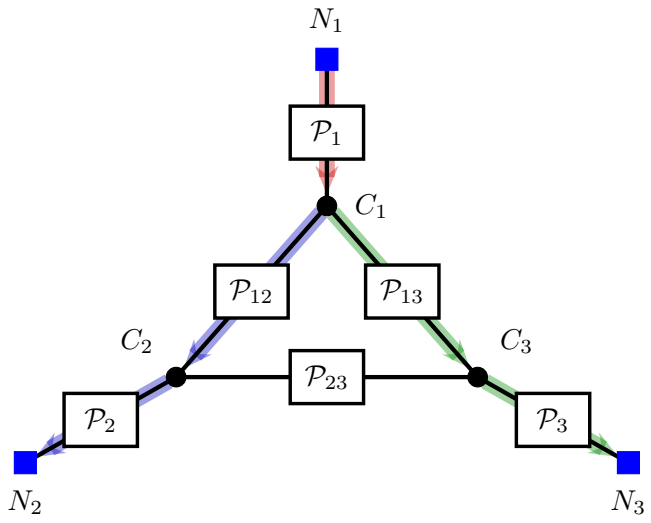
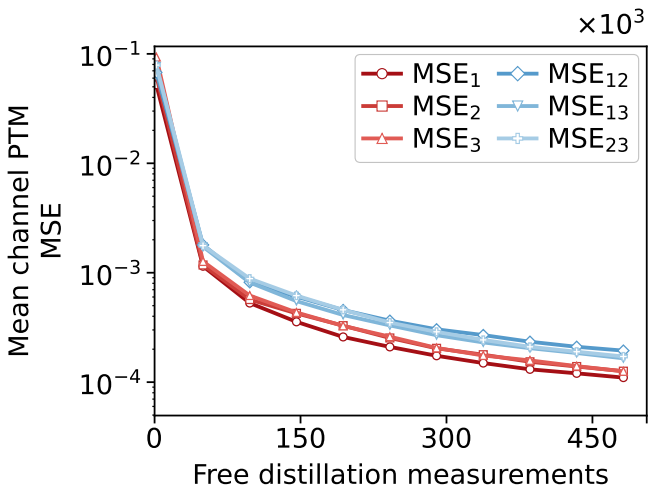
\begin{figure}[tb]
\centering

% Left panel: network topology.
\begin{subfigure}[b]{0.24\textwidth}
\centering
\vspace{0pt}
\resizebox{\linewidth}{!}{%
\begin{tikzpicture}[
    line/.style={
        draw=black,
        line width=1.5pt
    },
    probe/.style={
        line width=5.5pt,
        opacity=0.38,
        -{Stealth[length=3.5mm,width=2.8mm]},
        shorten <=3pt,
        shorten >=4pt
    },
    proc/.style={
        rectangle,
        draw=black,
        fill=white,
        line width=1.2pt,
        minimum width=0.90cm,
        minimum height=0.65cm,
        inner sep=2pt
    },
    endpoint/.style={
        rectangle,
        fill=blue,
        draw=blue,
        minimum size=0.27cm,
        inner sep=0pt
    },
    router/.style={
        circle,
        fill=black,
        draw=black,
        minimum size=0.24cm,
        inner sep=0pt
    }
]

\coordinate (C1) at (0,1.25);
\coordinate (C2) at (-1.85,-0.85);
\coordinate (C3) at (1.85,-0.85);
\coordinate (N1) at (0,3.05);
\coordinate (N2) at (-3.70,-1.90);
\coordinate (N3) at (3.70,-1.90);

\draw[probe,red!80!black] (N1)--(C1);
\draw[probe,blue!75!black] (C1)--(C2);
\draw[probe,blue!75!black] (C2)--(N2);
\draw[probe,green!55!black] (C1)--(C3);
\draw[probe,green!55!black] (C3)--(N3);

\draw[line] (N1)--(C1);
\draw[line] (C1)--(C2)--(N2);
\draw[line] (C1)--(C3)--(N3);
\draw[line] (C2)--(C3);

\node[proc] at (0,2.15) {$\mathcal P_1$};
\node[proc] at (-2.775,-1.375) {$\mathcal P_2$};
\node[proc] at (2.775,-1.375) {$\mathcal P_3$};
\node[proc] at (-0.925,0.20) {$\mathcal P_{12}$};
\node[proc] at (0.925,0.20) {$\mathcal P_{13}$};
\node[proc] at (0,-0.85) {$\mathcal P_{23}$};

\foreach \v in {C1,C2,C3}{
    \node[router] at (\v) {};
}
\node[anchor=west] at (0.22,1.25) {$C_1$};
\node[anchor=south east] at (-2.00,-0.68) {$C_2$};
\node[anchor=south west] at (2.00,-0.68) {$C_3$};

\foreach \v in {N1,N2,N3}{
    \node[endpoint] at (\v) {};
}
\node[above=6pt] at (N1) {$N_1$};
\node[below=6pt] at (N2) {$N_2$};
\node[below=6pt] at (N3) {$N_3$};

\end{tikzpicture}%
}
\caption{Six-link  network.}
\label{fig:triangle-leaf-network}
\end{subfigure}
\hfill
% Right panel: estimation error.
\begin{subfigure}[b]{0.24\textwidth}
\centering
\vspace{0pt}
\includegraphics[width=\linewidth]{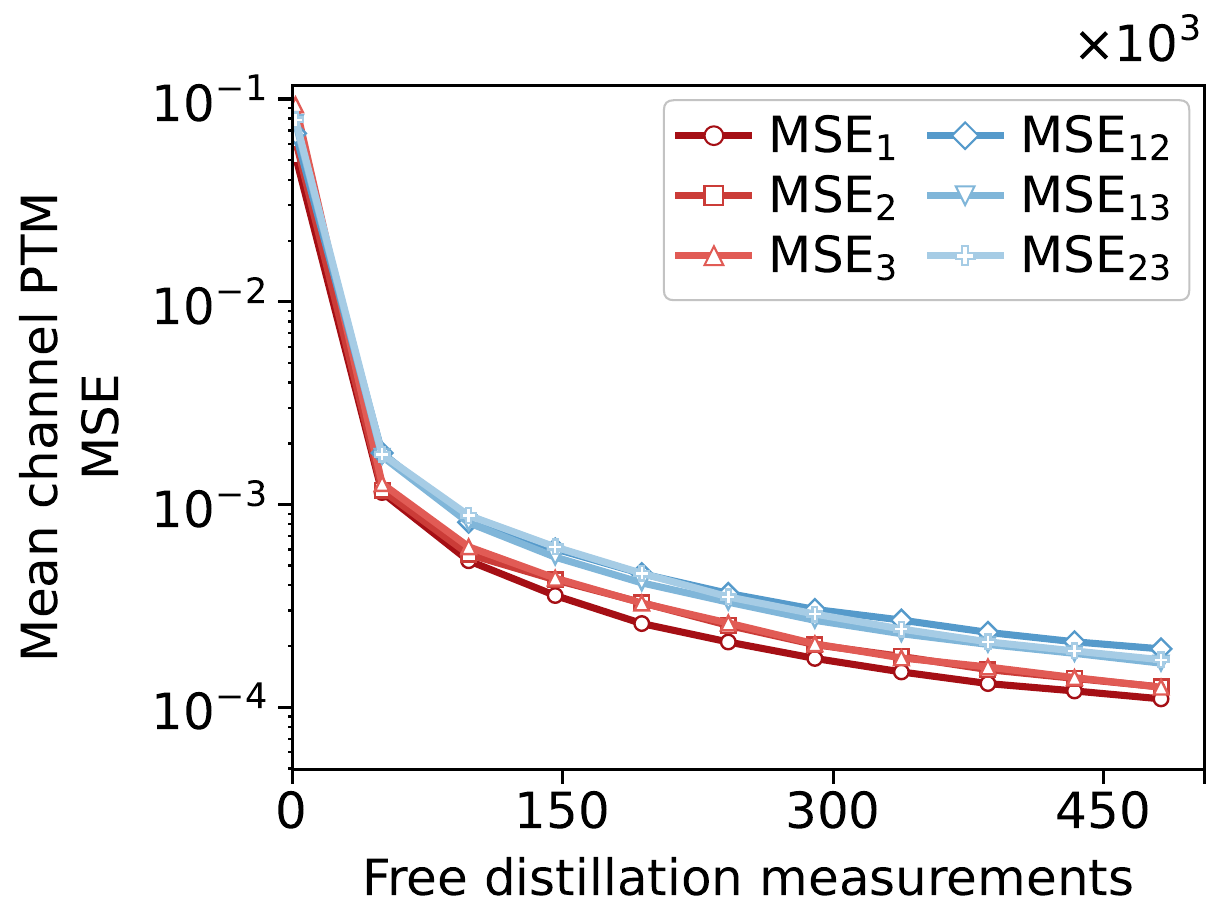}
\caption{Mean channel PTM MSE.}
\label{fig:triangle-edge-mse}
\end{subfigure}

\caption{Network topology and tomography performance in a six-link
network.
(a) Peripheral monitors $N_1,N_2,N_3$ connect to internal nodes
$C_1,C_2,C_3$. 
Colored arrows illustrate the effective star centered at $C_1$.
% Colored arrows illustrate an effective star centered at $C_1$, with channels $\mathcal P_1$, $\mathcal P_2\circ\mathcal P_{12}$, and $\mathcal P_3\circ\mathcal P_{13}$.
% Analogous constructions at $C_2$ and $C_3$ provide the observations
% used for the two-stage reconstruction.
(b) MSE of the estimated PTM eigenvalues for each channel,
averaged over its three Pauli components, versus the number of
distillation measurements reused for tomography.
Red and blue curves correspond to the outer and internal channels,
respectively.
}
% Red curves correspond to the outer channels
% $\mathcal P_1,\mathcal P_2,\mathcal P_3$, and blue curves correspond
% to the  inner channels
% $\mathcal P_{12},\mathcal P_{13},\mathcal P_{23}$.}
\label{fig:triangle-network-results}
\end{figure}

To illustrate the extension of our framework to more general
network topologies without degree-two nodes, as discussed in
Remark~\ref{remark6}, we consider a six-link  network
shown in Fig.~\ref{fig:triangle-leaf-network}.
All six links are also modeled as depolarizing channels.
In the channel order
$(\mathcal P_1,\mathcal P_2,\mathcal P_3,
  \mathcal P_{12},\mathcal P_{13},\mathcal P_{23})$,
the true PTM eigenvalues are
$\boldsymbol q_P=\frac{1}{75}(73,72,71,70,69,68)$
for each $P\in\{X,Y,Z\}$.
\jce{} reconstructs
all eighteen Pauli-channel parameters without knowl-
edge of the depolarizing structure.

We apply \jce{} to three effective stars centered at
$C_1$, $C_2$, and $C_3$.
For example, the star centered at $C_1$ has effective
channels $\mathcal P_1$, $\mathcal P_2\circ\mathcal P_{12}$,
and $\mathcal P_3\circ\mathcal P_{13}$.
For each effective star, we perform 2 \unicast{}
double-selection configurations and 3 modified
\mergecast{} double-selection configurations, with and
without Clifford dressing.
In the first stage, we estimate the outer channels
and the composite branches.
In the second stage, we recover the internal-channel
parameters by dividing the estimated composite-branch
PTM parameters by the corresponding outer-channel
estimates. One complete round across the three effective stars
executes 15 configurations and measures 60 qubits.

Fig.~\ref{fig:triangle-edge-mse} shows that 
the MSE decreases overall for all six channels as the
measurement budget increases.
In this setting, the outer channels exhibit lower
MSE than the internal channels, consistent with
the additional error propagation introduced by
the second reconstruction stage.
These results demonstrate the applicability of
the proposed reconstruction procedure to a network
beyond the three-link star topology.

\section{Conclusion}

In this work, we presented a distillation-assisted framework for quantum
network tomography that uses the same measurement statistics to characterize
internal links and support entanglement distillation. For a three-link
star network with Pauli channels, we combined \unicast{} and
\mergecast{} preparations with Clifford dressing to develop two estimators
that recover all channel parameters without dedicated tomography
measurements.
\jce{} exploits marginal and joint coincidence statistics for higher
estimation efficiency under a source-state fidelity
condition, whereas \mce{} removes this condition through uniform
Clifford dressing at the cost of more configurations.
% The \jce{} exploits marginal and joint coincidence statistics to improve
% estimation accuracy under a source-state fidelity condition, while the
% \mce{} removes this requirement through uniform Clifford dressing at the
% cost of additional configurations. Among them, \jce{} is more efficient in terms of the measurement requirement, 
% while \mce{} has wider applicability that is free of the source-state fidelity condition.
Qiskit simulations showed that both estimators accurately
reconstruct link channels while retaining entangled pairs with improved
fidelity, and an extension to a six-link network demonstrated applicability beyond the star topology. These results establish distillation-assisted tomography as a promising
approach to simultaneous channel characterization and high-fidelity
entanglement distribution.

% Future work will extend the framework to account for state preparation
% and measurement (SPAM) errors and explore its application to more
% general network topologies. Other directions include exploring
% probing protocols beyond \unicast{} and \mergecast{}, and studying
% how monitor placement and probe-path selection affect identifiability
% and estimation precision
% \cite{raghunadhan2026identifiabilityestimationprecisionquantum,raghunadhan2026identifiabilityquantumstateprocess}.

\appendices
\section{Details of the \mergecast Preparation in
Fig.~\ref{fig:modified-mergecast}}

We derive the states at slices \(1\)--\(4\) of
Fig.~\ref{fig:modified-mergecast}.
Monitor \(N_2\) prepares a Bell pair, retains one qubit \(R\),
and sends the other qubit \(T\) through \(\mathcal P_2\).
Meanwhile, monitor \(N_1\) sends an auxiliary qubit \(A\),
initialized in \(\ket{0}\), through \(\mathcal P_1\).
We use the tensor-product ordering \((R,T,A)\).

Following the Pauli--Liouville convention in the preliminaries,
the coefficient associated with a three-qubit Pauli operator
\(P\) is \(s_P(\rho):=\operatorname{Tr}(P^\dagger\rho)\).
All states considered before discarding \(A\) are supported on
the operator subspace spanned by the ordered basis
\begin{equation}
    \mathcal B_3 :=
    \left(III,IIZ,XXI,XXZ,YYI,YYZ,ZZI,ZZZ\right),
\end{equation}
where, for example,
\(XXZ:=X_R\otimes X_T\otimes Z_A\).
We denote the corresponding restricted coefficient vector by
\(\lvert\rho\rangle\rangle_{\mathcal B_3}\).
After discarding \(A\), we use
\(\plket{\rho}\) for the restricted
two-qubit representation with respect to
\((II,XX,YY,ZZ)\), as in the main text.

At slice \(1\), the joint state is
\begin{equation}
    \rho_{RTA}^{(1)}
    =
    \ket{\Phi^+}\!\bra{\Phi^+}_{RT}
    \otimes
    \ket{0}\!\bra{0}_A,
\end{equation}
with restricted Pauli--Liouville vector
\begin{equation}
    \left.\left|\rho_{RTA}^{(1)}\right\rangle
    \!\right\rangle_{\mathcal B_3}
    =
    \begin{bmatrix}
        1\\
        1\\
        1\\
        1\\
        -1\\
        -1\\
        1\\
        1
    \end{bmatrix}.
\end{equation}

At slice \(2\), qubits \(T\) and \(A\) have passed through
\(\mathcal P_2\) and \(\mathcal P_1\), respectively. Thus,
\begin{equation}
    \rho_{RTA}^{(2)}
    =
    \left(
        \mathcal I_R\otimes\mathcal P_2\otimes\mathcal P_1
    \right)
    \left(\rho_{RTA}^{(1)}\right),
\end{equation}
and
\begin{equation}
  \left.  \left|\rho_{RTA}^{(2)}\right\rangle\!
    \right\rangle_{\mathcal B_3}
    =
    \begin{bmatrix}
        1\\
        q_{Z,1}\\
        q_{X,2}\\
        q_{X,2}q_{Z,1}\\
        -q_{Y,2}\\
        -q_{Y,2}q_{Z,1}\\
        q_{Z,2}\\
        q_{Z,2}q_{Z,1}
    \end{bmatrix}.
\end{equation}

The central node \(C\) applies
\(U_C:=\operatorname{CNOT}_{A\rightarrow T}\), with the
auxiliary qubit as the control and the transmitted Bell-pair
qubit as the target. Immediately after this operation,
\begin{equation}
    \widetilde{\rho}_{RTA}^{(3)}
    =
    U_C\rho_{RTA}^{(2)}U_C^\dagger.
\end{equation}
Conjugation by \(U_C\) exchanges
\begin{equation}
    YYI\longleftrightarrow YYZ,
    \qquad
    ZZI\longleftrightarrow ZZZ,
\end{equation}
and leaves the other elements of \(\mathcal B_3\) unchanged.
Consequently,
\begin{equation}
     \left.  \left|\widetilde{\rho}_{RTA}^{(3)}\right\rangle\!\right\rangle_{\mathcal B_3}
    =
    \begin{bmatrix}
        1\\
        q_{Z,1}\\
        q_{X,2}\\
        q_{X,2}q_{Z,1}\\
        -q_{Z,1}q_{Y,2}\\
        -q_{Y,2}\\
        q_{Z,1}q_{Z,2}\\
        q_{Z,2}
    \end{bmatrix}.
\end{equation}

Node \(C\) then discards the auxiliary qubit. Since
\(\operatorname{Tr}(Z)=0\), only Pauli strings with the
identity on \(A\) contribute to the reduced state.
Therefore, the two-qubit state at slice \(3\) is
\begin{equation}
    \rho_{RT}^{(3)}
    :=
    \operatorname{Tr}_A
    \left(\widetilde{\rho}_{RTA}^{(3)}\right),
\end{equation}
with
\begin{equation}
  \left.  \left|\rho_{RT}^{(3)}\right\rangle\!\right\rangle_B
    =
    \begin{bmatrix}
        1\\
        q_{X,2}\\
        -q_{Z,1}q_{Y,2}\\
        q_{Z,1}q_{Z,2}
    \end{bmatrix}.
\end{equation}

Finally, node \(C\) forwards qubit \(T\) to monitor \(N_3\)
through \(\mathcal P_3\). At slice \(4\), the resulting
source state shared by monitors \(N_2\) and \(N_3\), before
double-selection distillation, is
\begin{equation}
    \rho_{m,23}
    =
    \left(\mathcal I_R\otimes\mathcal P_3\right)
    \left(\rho_{RT}^{(3)}\right).
\end{equation}
Its restricted Pauli--Liouville vector is
\begin{equation}
     \left.  \left|\rho_{\text {m},23}\right\rangle\right\rangle_B
    =
    \begin{bmatrix}
        1\\
        q_{X,2}q_{X,3}\\
        -q_{Z,1}q_{Y,2}q_{Y,3}\\
        q_{Z,1}q_{Z,2}q_{Z,3}
    \end{bmatrix}.
    \label{eq:mergecast-slice-state}
\end{equation}

\bibliographystyle{IEEEtran}
{\footnotesize
\bibliography{ref}
}

\end{document}